\documentclass[11pt,a4paper]{article}
\usepackage{jheppub}
\usepackage[T1]{fontenc}

\usepackage[english]{babel}

\usepackage{amsmath}
\usepackage{graphicx}
\usepackage{tikz}
\usetikzlibrary{decorations.pathmorphing,decorations.markings,arrows.meta}
\usepackage{booktabs}
\usepackage{array}
\usepackage{amssymb}
\usepackage{mathtools}
\usepackage{makecell}

\preprint{USTC-ICTS/PCFT-26-108}

\title{Numerical two-loop six-gluon QCD amplitudes  }

\author[a]{Yuanche Liu}
\author[b,a]{Yu Wu}
\author[c]{Zihua Yang}
\author[a,d,e]{Yang Zhang}

\affiliation[a]{Interdisciplinary Center for Theoretical Study, University of Science and Technology of China, Hefei, Anhui 230026, China}
\affiliation[b]{Laboratoire d'Annecy de Physique Th\'eorique (LAPTh), Universit\'e Savoie Mont Blanc, CNRS, 9 Chemin de Bellevue, F-74940 Annecy, France}
\affiliation[c]{School of Physical Sciences, University of Science and Technology of China, Hefei, Anhui 230026, China}
\affiliation[d]{Peng Huanwu Center for Fundamental Theory, Hefei, Anhui 230026, China}
\affiliation[e]{Center for High Energy Physics, Peking University, Beijing 100871, People's Republic of China}

\emailAdd{liuyuanche@mail.ustc.edu.cn}
\emailAdd{wy626@mail.ustc.edu.cn}
\emailAdd{yangzihua@mail.ustc.edu.cn}
\emailAdd{yzhphy@ustc.edu.cn}

\abstract{
We compute the planar leading-colour two-loop six-gluon amplitudes in
massless QCD at physical phase-space points for all eight independent helicity configurations, retaining
the full dependence on $N_f/N_c$. The amplitudes are reduced to pure integrals in the 't~Hooft--Veltman
scheme, which are evaluated in the physical $2\to 4$ scattering region and
transported between kinematic points by solving canonical differential
equations, in agreement with independent direct evaluations. The results also confirm the known analytic all-plus amplitude and the bootstrapped maximal-weight MHV amplitudes. The MHV symbols lie entirely within the known 137-letter alphabet, whereas the NMHV symbols require eleven additional letters, providing new input for future bootstrap calculations. This work is an important step towards next-to-next-to-leading order predictions for four-jet production in QCD. 
}

\begin{document}
\maketitle
\flushbottom

\section{Introduction}

Events with several jets test QCD over a wide range of momentum scales and form an important background to searches at hadron colliders. Four-jet measurements resolve not only the overall production rate but also invariant masses and angular correlations among the jets~\cite{ATLAS:2015xtc}. Describing these observables requires control over radiative corrections: the Born cross section starts at $\alpha_s^4$, and its normalisation is strongly sensitive to the renormalisation scale. Next-to-leading-order (NLO) calculations of four-jet production substantially reduced this dependence and made detailed comparisons with LHC data possible~\cite{Bern:2011ep,Badger:2012pf}. Efficient numerical libraries for the underlying one-loop amplitudes were essential to this progress~\cite{Badger:2012pg}.

The extension to next-to-next-to-leading order (NNLO) places much greater demands on both virtual amplitudes and the treatment of unresolved radiation. NNLO calculations are available for inclusive jet production~\cite{Currie:2016bfm} and for three-jet observables, where they substantially reduce the scale dependence~\cite{Czakon:2021mjy}. Photon production with two jets provides a further example of two-loop five-point amplitudes entering a complete NNLO prediction~\cite{Badger:2023mgf}. For four-jet production, the corresponding virtual ingredients include two-loop six-parton amplitudes. The six-gluon amplitude is the purely gluonic member of this set and contributes to the double-virtual correction to $gg\to gggg$.

At five points, the development from numerical benchmarks to analytic amplitudes illustrates how this programme can proceed. Direct evaluations established the planar two-loop five-gluon amplitudes for all independent helicities~\cite{Badger:2017jhk,Abreu:2017hqn}. Analytic results followed for the single-minus sector and then for the complete planar five-gluon and five-parton amplitudes~\cite{Badger:2018enw,Abreu:2018zmy,Abreu:2019odu}. Finite-field reconstruction~\cite{Peraro:2016wsq,Peraro:2019svx,Klappert:2019FireFly,Klappert:2020FireFly} and canonical differential equations~\cite{Henn:2013pwa} helped make these calculations tractable, while pentagon-function bases supplied a common language for their analytic expressions and numerical evaluation~\cite{Gehrmann:2018yef,Chicherin:2020oor}. The resulting leading-colour amplitudes were made available throughout the physical three-jet region~\cite{Abreu:2021oya}. Full-colour five-parton results have since been obtained by independent approaches~\cite{Agarwal:2023suw,DeLaurentis:2023nss,DeLaurentis:2023izi}.

Six-particle scattering introduces new analytic structure as well as a larger reduction problem. Independent three-particle channels and additional algebraic roots enlarge the space of functions that can appear. The two-loop all-plus amplitude provided an early six-gluon result, both in the planar limit and subsequently with full colour dependence~\cite{Dunbar:2016gjb,Badger:2016ozp,Dalgleish:2020mhd}. For general helicities, recent calculations of planar six-point integrals have established the canonical differential equations and the function space needed through the finite part~\cite{Henn:2024sixpoint,Abreu:2024sixpoint,Henn:2025space}, with the extension to higher orders in the dimensional regulator given in ref.~\cite{Liu:2026sixpoint}. These integral results make it possible to study how much of the available function space survives in QCD amplitudes.

In planar $\mathcal N=4$ super Yang--Mills theory, the first non-trivial remainder function beyond the Bern--Dixon--Smirnov (BDS) ansatz~\cite{Bern:2005BDS} arises in the two-loop six-point MHV amplitude~\cite{Bern:2008sixMHV}.  The same function of three dual conformal cross ratios appears in the lightlike hexagonal Wilson loop~\cite{Drummond:2007hexBDS,Drummond:2008hexMHV}.  The analytic evaluation of the remainder~\cite{DelDuca:2009hex,DelDuca:2010hex} led to a compact representation in terms of classical polylogarithms~\cite{Goncharov:2010classical}.  In the NMHV sector, Kosower, Roiban and Vergu~\cite{Kosower:2010sixNMHV} studied the parity-even part of the two-loop six-point amplitude numerically.  Dixon, Drummond and Henn~\cite{Dixon:2011sixNMHV} subsequently obtained the full two-loop six-point NMHV ratio function analytically. A complementary approach determines amplitudes from their singularities and physical limits. Steinmann relations have proved particularly useful in restricting six-point bootstrap ans\"atze in planar $\mathcal N=4$ super Yang--Mills theory~\cite{Caron-Huot:2016owq}. 

The QCD amplitudes, in general, have more complicated structures than the corresponding $\mathcal N=4$ super Yang--Mills amplitudes. Recently, the maximal-weight six-gluon MHV symbols have now been constructed by combining leading singularities with the known integral alphabet~\cite{Henn:2024sixpoint,Abreu:2024sixpoint,Henn:2025space} and physical constraints~\cite{Carrolo:2025bootstrap,Carrolo:2026qcd}. The weight-four symbols of the MHV finite remainders involve only $137$ letters.  Does this alphabet also suffice for the lower-weight MHV symbols and for the NMHV symbols at all weights? A direct calculation with quark loops can also distinguish relations shared by the different flavour contributions from those specific to pure Yang--Mills theory.

Two-loop six-point QCD amplitudes are essential for NNLO predictions of four-jet production at the LHC.  The ratio of inclusive four-jet to three-jet cross sections is particularly useful for determining $\alpha_s$, as it is proportional to $\alpha_s$ at leading order~\cite{Badger:2013JetRatios}.  More generally, the methods developed here can be extended to other massless six-point amplitudes relevant to NNLO QCD corrections, including diphoton production in association with two jets.

In this paper we compute the planar leading-colour two-loop six-gluon amplitudes in massless QCD numerically at phase-space points in the physical $2\to4$ region. We calculate all eight independent six-gluon helicity configurations,
\begin{equation}
\begin{gathered}
  ++++++,\quad -+++++,\quad --++++,\quad -+-+++,\\
  -++-++,\quad ---+++,\quad --+-++,\quad -+-+-+ .
\end{gathered}
  \label{eq:helicity-list}
\end{equation}
These comprise the all-plus, one-minus, maximally helicity-violating (MHV) and next-to-maximally-helicity-violating (NMHV) amplitudes. The results retain their complete dependence on the flavour ratio $\rho=N_f/N_c$, 
including massless fundamental Dirac-quark loops. We use the 't Hooft--Veltman scheme, with $D_s=D=4-2\epsilon$.

We construct the amplitudes from QCD Feynman diagrams and reduce the integrals at fixed external kinematics to a basis of pure integrals~\cite{Henn:2025space}, keeping their coefficients exact in the dimensional regulator. Expressing the results in terms of pure integrals gives access to both numerical Laurent coefficients and ordinary symbols of the QCD amplitudes through weight four. For the numerical evaluation, the pure integrals are evaluated at a base point P1 with the package AMFlow~\cite{Liu:2022chg} and then transported to additional points with the package \textsc{CHESS}~\cite{LiuZhang:CHESS}. We provide the bare and UV-renormalized QCD amplitudes, as well as the finite remainders defined by Catani subtraction~\cite{Catani:1998nv} at different kinematic points, in the form of high-precision numerical amplitudes and symbols with exact numerical coefficients.

We validate the amplitudes through several independent checks.  The ordinary symbols satisfy the external-gluon Ward identities through $\mathcal O(\epsilon^0)$ for all helicities and flavour coefficients.  The complete pole structure agrees with universal infrared factorisation~\cite{Catani:1998nv,Becher:2009cu,Gardi:2009qi}.  In the pure Yang--Mills limit, our numerical two-loop six-gluon all-plus finite remainder agrees with known analytic results~\cite{Dunbar:2016gjb,Dunbar:2017analytic}.  Finally, the maximal-weight MHV finite-remainder symbols reproduce the bootstrap results~\cite{Carrolo:2025bootstrap,Carrolo:2026qcd} after the kissing-box prefactor correction presented in section~\ref{sec:bootstrap_comparison}.


This calculation establishes a workflow for two-loop six-gluon QCD amplitudes in the physical $2\to4$ region.  It provides a foundation for large-scale numerical calculations of the NNLO four-jet double-virtual correction.  The framework combines diagram generation, integral reduction, numerical integral evaluation, renormalisation and finite-remainder extraction, supporting future analytic calculations through rational reconstruction of the pure-integral coefficients.

Our results uncover new analytic structure in two-loop six-point QCD amplitudes.  Most notably, the maximal-weight NMHV finite remainders contain eleven letters beyond the previously known $137$-letter MHV alphabet~\cite{Carrolo:2025bootstrap,Carrolo:2026qcd}, yielding a $148$-letter NMHV alphabet.  We identify the pure integrals responsible for these additional letters and determine the lower-weight symbols, providing new constraints on the function space relevant to future bootstrap calculations.

The paper is organised as follows. Section 2 introduces the kinematics and integral families. Section 3 presents the amplitude construction, renormalisation and subtraction, followed by the numerical results and symbol analysis. Section 4 collects the consistency checks and comparisons with previous calculations. We conclude in section 5.

\section{Kinematics and Integral Families}
\subsection{Kinematics}

We consider the colour-ordered scattering of six massless gluons,
\begin{equation}
  g(p_1,h_1)+\cdots+g(p_6,h_6)\longrightarrow 0,
  \qquad p_i^2=0,\qquad \sum_{i=1}^6p_i=0,
  \label{eq:kinematics}
\end{equation}
where all momenta are taken outgoing and the helicities $h_i$ are specified in eq.~\eqref{eq:helicity-list}. We use the mostly-minus metric, $\eta_{\mu\nu}=\mathrm{diag}(1,-1,-1,-1)$, and the standard spinor-helicity conventions
\begin{equation}
  p_{i,\alpha\dot\alpha}=\lambda_{i,\alpha}\widetilde\lambda_{i,\dot\alpha},
  \qquad
  \langle ij\rangle=\epsilon^{\alpha\beta}\lambda_{i,\alpha}\lambda_{j,\beta},
  \qquad
  [ij]=\epsilon^{\dot\alpha\dot\beta}
       \widetilde\lambda_{i,\dot\alpha}\widetilde\lambda_{j,\dot\beta}.
  \label{eq:spinor-conventions}
\end{equation}
The spinor products obey $s_{ij}=\langle ij\rangle[ji]$. For bookkeeping, we use the following nine Mandelstam invariants:
\begin{equation}
  \mathcal{S}=\{s_{12},s_{23},s_{34},s_{45},s_{56},s_{61},
  s_{123},s_{234},s_{345}\},\qquad
  s_{i\cdots j}=(p_i+\cdots+p_j)^2 .
  \label{eq:nine-invariants}
\end{equation}
For two ordered sets of vectors, we define the Gram matrix by\begin{equation}\left[G\!\left(\begin{matrix}u_1,\ldots,u_n\\ v_1,\ldots,v_n\end{matrix}\right)\right]_{ab}=2\,u_a\!\cdot v_b,\qquad 1\leq a,b\leq n,\label{eq:gram-matrix-definition}\end{equation}and abbreviate $G(i_1,\ldots,i_k)\equiv G\!\left(\begin{matrix}p_{i_1},\ldots,p_{i_k}\\ p_{i_1},\ldots,p_{i_k}\end{matrix}\right)$ when the two vector lists coincide. Here and below, $G$ denotes the matrix itself, while its determinant is written as $\det G$. We define the parity-odd contractions by
\begin{equation}
\epsilon_{ijkl}=4i\,\varepsilon_{\mu\nu\rho\sigma}
 p_i^\mu p_j^\nu p_k^\rho p_l^\sigma,\qquad
 \varepsilon_{0123}=+1 .
 \label{eq:epsilon1234-definition}
\end{equation}

The external momenta are kept in four dimensions~\cite{Abreu:2024sixpoint,Henn:2025space}. Consequently, any five of them are linearly dependent and
\begin{equation}
    \det G(1,2,3,4,5)=0\,.
\label{eq:Gram5_constaint}
\end{equation}
Thus the nine variables in eq.~\eqref{eq:nine-invariants} obey one relation, leaving eight independent kinematic degrees of freedom. With the normalization in eq.~\eqref{eq:gram-matrix-definition}, the parity-odd contractions satisfy $\epsilon_{ijkl}^2=\det G(i,j,k,l)$. This work focuses on the physical scattering region $12\to3456$, which is defined by the channel sign conditions,
\begin{align}
&s_{12},s_{34},s_{35},s_{36},s_{45},s_{46},s_{56}>0,\nonumber\\
&s_{13},s_{14},s_{15},s_{16},s_{23},s_{24},s_{25},s_{26}<0.
 \label{eq:physical-channel-signs}
\end{align} 
and the Gram determinant conditions \cite{Liu:2026sixpoint},
\begin{align}
 \det G(i,j,k)>0, \text{distinct $i,j,k$}\nonumber \\
 \det G(i,j,k,l)<0, \text{distinct $i,j,k,l$}
 \label{eq:physical-gram-inertia}
\end{align}

For the physical $2\to4$ region, we use the rational momentum-twistor chart~\cite{Liu:2026sixpoint,Chicherin:privateTwistors}. The six twistors are defined by $Z_i^A=(\lambda_{i,\alpha},\mu_i^{\dot\alpha})$, $i=1,\ldots,6$. This chart depends on eight independent coordinates $x_1,\ldots,x_8$.
This parametrization enforces the mass-shell conditions and momentum conservation and satisfies the five-vector Gram constraint~\eqref{eq:Gram5_constaint} identically. It also rationalizes the spinor products and the parity-odd contractions $\epsilon_{ijkl}$. Real values of the $x_i$ therefore provide a convenient route to points satisfying the physical-channel sign conditions~\eqref{eq:physical-channel-signs} and Gram-determinant sign conditions~\eqref{eq:physical-gram-inertia}.

Using these twistor coordinates, we choose the following reference point P1 in the physical region: 
\begin{equation}
    \big(x_1,x_2,\ldots,x_8\big)_{P1}=\\\bigg(2,\frac{1}{2},-1,1,-1,-2,-\frac{1}{2},2\bigg)\,
\end{equation}
In terms of invariant kinematic data, P1 is specified by\begin{gather}
\mathcal{S}_{\mathrm{P1}}={}
\left(\frac{325}{16},-\frac{181}{16},\frac{65}{8},
\frac94,\frac{19}{8},-\frac{19}{16},7,-\frac{109}{16},\frac{115}{8}\right),\quad 
\epsilon_{1234}=\frac{65}{16}i
\label{eq:point-invariants}
\end{gather}
Following the standard differential-equation approach, the master integrals are first evaluated at P1, where the boundary data are specified. Their values at other points in the physical region can then be obtained by numerical transport. 

In this work, we evaluate the two-loop six-point planar QCD amplitudes at P1 and at additional points in the physical $2\to4$ scattering region, including P2: 
\begin{equation}
    \big(x_1,x_2,\ldots,x_8\big)_{P2}=\\\bigg(2,\frac{1}{2},-1,1,-1,-2,-\frac{1}{2},3\bigg)\,
\end{equation}
whose invariant kinematic data are
\begin{gather}
\mathcal{S}_{\mathrm{P2}}={}
\left(\frac{325}{16},-\frac{365}{24},\frac{39}{4},
\frac{21}{8},\frac{7}{16},-\frac{3}{16},
\frac{55}{16},-\frac{109}{12},\frac{155}{8}\right),
\quad 
\epsilon_{1234}\big|_{P2}=-\frac{365i}{16}
\label{eq:point-invariants}
\end{gather}

For the loop-amplitude calculation, 
we use dimensional regularisation with $D=4-2\epsilon$ for the loop momenta, together with the HV prescription. The external momenta and helicity states are four-dimensional, whereas loop momenta and internal polarisation sums are continued to $D$ dimensions. In particular, the internal spin dimension is set to $D_s=D$. We choose units in which the renormalisation scale satisfies $\mu^2=1$. 

\subsection{Integral Families}
\label{sec:integral_families}

The planar two-loop six-point integrals needed below can be organised into the hexagon-box (HB) and double-pentagon (DP) families and their sub-sectors. Their evaluation by canonical differential equations is described in refs.~\cite{Henn:2024sixpoint,Abreu:2024sixpoint,Henn:2025space,Liu:2026sixpoint}. We briefly recall the conventions and the analytic information used in this work.

We adopt the eleven inverse propagators of ref.~\cite{Liu:2026sixpoint}, writing $p_{i\cdots j}=p_i+\cdots+p_j$:
\begin{equation}
\begin{aligned}
D_1&=\ell_1^2,&D_2&=(\ell_1-p_1)^2,&D_3&=(\ell_1-p_{12})^2,\\
D_4&=(\ell_1-p_{123})^2,&D_5&=(\ell_1+\ell_2)^2,&D_6&=\ell_2^2,\\
D_7&=(\ell_2-p_6)^2,&D_8&=(\ell_2-p_{56})^2,&D_9&=(\ell_2+p_{123})^2,\\
D_{10}&=(\ell_1+p_{56})^2,&D_{11}&=(\ell_2+p_{12})^2.&&
\end{aligned}
\label{eq:families-propagators}
\end{equation}
Momentum conservation makes this choice identical to the convention in that reference. Scalar integrals are labelled by eleven integer indices,
\begin{equation}
J(a_1,\ldots,a_{11})=
\int\frac{d^D\ell_1}{i\pi^{D/2}}\frac{d^D\ell_2}{i\pi^{D/2}}
\prod_{j=1}^{11}\frac{1}{(D_j+i0)^{a_j}},\qquad D=4-2\epsilon.
\label{eq:families-scalar}
\end{equation}
The HB and DP’ top sectors are, respectively,
\begin{equation}
\mathrm{HB}:(1,1,1,1,1,1,1,1,0,1,0),\qquad
\mathrm{DP}:(1,1,1,1,1,1,1,1,1,0,0).
\label{eq:families-sectors}
\end{equation}
Each top sector  has nine propagators. The remaining two slots describe irreducible scalar products.Figure~\ref{fig:families-hb-dp} fixes the external ordering and the propagator labels.

\begin{figure}[tbp]\centering\begin{minipage}{.48\linewidth}\centering\begin{tikzpicture}[scale=.82, every node/.style={font=\small}, line width=.8pt]\coordinate (u) at (0,.75);       \coordinate (v) at (0,-.75);\coordinate (a) at (-1.426585,1.213525);  \coordinate (b) at (-2.308263,0);\coordinate (c) at (-1.426585,-1.213525); \coordinate (d) at (1.426585,-1.213525);\coordinate (e) at (2.308263,0);      \coordinate (f) at (1.426585,1.213525);\draw (u)--node[above]{$D_4$}(a)--node[left]{$D_3$}(b)--node[left]{$D_2$}(c)--node[below]{$D_1$}(v);\draw (u)--node[left]{$D_5$}(v);\draw (v)--node[below]{$D_6$}(d)--node[right]{$D_7$}(e)--node[right]{$D_8$}(f)--node[above]{$D_9$}(u);\draw (a)--(-1.426585,2.05) node[above]{$p_3$};\draw (b)--(-3.05,0) node[left]{$p_2$};\draw (c)--(-1.426585,-2.05) node[below]{$p_1$};\draw (f)--(1.426585,2.05) node[above]{$p_4$};\draw (e)--(3.05,0) node[right]{$p_5$};\draw (d)--(1.426585,-2.05) node[below]{$p_6$};\end{tikzpicture}\\[3pt](a) Double-pentagon (DP)\end{minipage}\hfill\begin{minipage}{.48\linewidth}\centering\begin{tikzpicture}[scale=.76, every node/.style={font=\small}, line width=.8pt]\coordinate (u) at (0,1);          \coordinate (v) at (0,-1);\coordinate (a) at (-1.25,1.72);   \coordinate (b) at (-2.35,.82);\coordinate (c) at (-2.35,-.82);   \coordinate (d) at (-1.25,-1.72);\coordinate (e) at (1.35,1);       \coordinate (f) at (1.35,-1);\draw (u)--node[above]{$D_{10}$}(a)--node[above left]{$D_4$}(b)--node[left]{$D_3$}(c)--node[below left]{$D_2$}(d)--node[below]{$D_1$}(v);\draw (u)--node[left]{$D_5$}(v);\draw (u)--node[above]{$D_8$}(e)--node[right]{$D_7$}(f)--node[below]{$D_6$}(v);\draw (a)--(-1.25,2.42) node[above]{$p_4$};\draw (b)--(-3.02,1.28) node[above left]{$p_3$};\draw (c)--(-3.02,-1.28) node[below left]{$p_2$};\draw (d)--(-1.25,-2.42) node[below]{$p_1$};\draw (e)--(1.95,1.62) node[above]{$p_5$};\draw (f)--(1.95,-1.62) node[below]{$p_6$};\end{tikzpicture}\\[3pt](b) Hexagon-box (HB)\end{minipage}\caption{The two nine-propagator parent topologies in the convention of eq.~\eqref{eq:families-propagators}. All external momenta are outgoing. The auxiliary inverse propagators are not drawn.}\label{fig:families-hb-dp}\end{figure}

For a fixed external ordering, integration-by-parts (IBP) reduction gives 202 HB and 267 DP master integrals, including sub-sectors~\cite{Abreu:2024sixpoint,Henn:2025space}. Pure bases are constructed using leading-singularity analysis and the Baikov representation, with numerators and normalisations chosen to give constant leading singularities. Chiral numerators supply useful four-dimensional candidates, while $D$-dimensional Baikov residues reveal information missed by four-dimensional cuts.  The resulting uniform-transcendental (UT) bases obey the canonical differential equation,
\begin{equation}
d\boldsymbol{I}^\text{Fam}(\boldsymbol{x},\epsilon)
=\epsilon\sum_{a\in\mathbb A}M_a^\text{Fam}\,d\log W_a(\boldsymbol{x})\,
\boldsymbol{I}^\text{Fam}(\boldsymbol{x},\epsilon),\qquad \text{Fam}\in\{\mathrm{HB},\mathrm{DP}\},
\label{eq:families-canonical}
\end{equation}
with constant rational matrices $M_a^\text{Fam}$. The higher-$\epsilon$-order analysis of ref.~\cite{Liu:2026sixpoint} completes the analytic differential equation system for the DP family.


The external permutations are generated by the dihedral transformations
\begin{equation}
\mathcal T:p_i\mapsto p_{i+1},\qquad
\mathcal R:p_i\mapsto p_{7-i},\qquad
\mathcal T^6=\mathcal R^2=1,\quad \mathcal R\mathcal T\mathcal R=\mathcal T^{-1},
\label{eq:families-dihedral}
\end{equation}
where indices are understood modulo six. Acting with $\mathcal T^k$ and $\mathcal R\mathcal T^k$, $k=0,\ldots,5$, gives twelve orderings for each family.  Permuted pure bases and differential equations are used for the corresponding two-loop amplitudes. 

For four-dimensional external kinematics, the complete alphabet contains 269 multiplicatively independent letters~\cite{Liu:2026sixpoint}. The 245-letter alphabet of refs.~\cite{Abreu:2024sixpoint,Henn:2025space}, which covers all HB and DP integrals except the five DP top-sector integrals, 
contains 156 even and 89 odd letters. The higher-weight completion~\cite{Liu:2026sixpoint} adds three even and 21 odd letters, giving 159 even and 110 odd letters in total. Here even and odd refer to the transformation of $d\log W_a$ under the relevant square-root sign reversal. 

Besides the parity-odd Gram roots, represented by the pseudoscalars $\epsilon_{ijkl}$ and
\begin{equation}
\Delta_6=\langle12\rangle[23]\langle34\rangle[45]\langle56\rangle[61]
-[12]\langle23\rangle[34]\langle45\rangle[56]\langle61\rangle,
\end{equation}
the alphabet involves five K\"all\'en roots,
\begin{equation}
\begin{gathered}
r_1=\sqrt{\lambda(s_{12},s_{34},s_{56})},\qquad r_2=\mathcal T(r_1),\\
r_3=\sqrt{\lambda(s_{12},s_{36},s_{45})},\qquad
r_4=\mathcal T(r_3),\qquad r_5=\mathcal T^2(r_3),\\
\lambda(a,b,c)=a^2+b^2+c^2-2ab-2ac-2bc.
\end{gathered}
\label{eq:families-kallen-roots}
\end{equation}
The additional DP top-sector letters involve three roots, 
\begin{equation}
F_4=\frac18\sqrt{\lambda(s_{45}\epsilon_{1236},s_{46}\epsilon_{1235},s_{56}\epsilon_{1234})},
\qquad \mathcal T(F_4),\qquad \mathcal T^2(F_4).
\label{eq:families-dp-root}
\end{equation}
Momentum twistors rationalise the pseudoscalars and $\Delta_6$, but the five $r_i$ and the three DP roots remain algebraic. 

The canonical equations, together with the weight-zero boundary values, determine the symbols for all two-loop six-point planar massless integrals with dihedral permutations. Only 167 letters occur in the integral symbols through weight four, comprising 108 even and 59 odd letters.


\begin{table}[tbp]
\centering
\begin{tabular}{lrrrr}
\hline
Weight $w$ & 1 & 2 & 3 & 4\\
\hline
Active letters through weight $w$ & 9 & 28 & 88 & 167\\
Independent HB and DP symbols at weight $w$ & 9 & 59 & 266 & 639\\
Independent HB and DP functions at weight $w$ & 9 & 60 & 273 & 654\\
\hline
\end{tabular}
\caption{Cumulative letter counts and the dimensions of the symbol and function spans of the HB and DP pure-integral components, combined over all $D_6$ permutations.  Both ranks are taken over $\mathbb Q$ at fixed weight.  The function ranks retain boundary contributions that the ordinary symbol discards.}
\label{tab:families-symbol-counts}
\end{table}

To find the linearly independent functions, we use the canonical equations~\eqref{eq:families-canonical} and the analytic boundary values at the symmetric Euclidean point~\cite{Henn:2025space}.  Let $\mathcal I^{(n)}$ be the column vector of all $12(267+202)=5628$ weight-$n$ components of the DP and HB pure integrals, including all $D_6$ permutations, and let $B^{(n)}$ denote its boundary value.  The combined canonical system gives
\begin{equation}
    d\mathcal I^{(n+1)}=\sum_{a\in\mathbb A}\mathcal M_a\,d\log W_a\,\mathcal I^{(n)}.
\end{equation}
Let $\mathcal R^{(n)}$ be the space of rational row vectors $v\in\mathbb Q^{1\times5628}$ satisfying $v\mathcal I^{(n)}=0$.  
The derivative constraints can be imposed letter by letter in the iterated-integral representation (see section~4.4 of ref.~\cite{Abreu:2022structures}).  
This gives the recursion
\begin{equation}
    \mathcal R^{(n+1)}=\bigl\{v\in\mathbb Q^{1\times5628}\mid vB^{(n+1)}=0,\quad v\mathcal M_a\in\mathcal R^{(n)}\ \text{for all }a\in\mathbb A\bigr\}.
\end{equation}
$\mathcal I^{(0)}=B^{(0)}$, so the recursion starts from $\mathcal R^{(0)}=\{v\in\mathbb Q^{1\times5628}\mid vB^{(0)}=0\}$.  We express the analytic boundary values in a basis of constants over $\mathbb Q$, so that the boundary condition becomes a system of rational linear equations. The countings of symbols and functions are summarized in table~\ref{tab:families-symbol-counts}. 

For numerical transport, high-precision values of the HB and DP pure integrals at a physical base point P1 can be obtained with AMFlow~\cite{Liu:2022chg}. These data initialise the transport. The package \textsc{CHESS}~\cite{LiuZhang:CHESS} implements Chebyshev pseudospectral integration of the canonical equations, in the physical region, following the strategy of ref.~\cite{Liu:2026sixpoint}.  The ref.~\cite{Abreu:2026Chebyshev} developed a related method that uses adaptive Chebyshev approximations to solve canonical differential equations for Feynman integrals.  Ref.~\cite{Czakon:2026canonical} presents an alternative method for solving canonical differential equations numerically and provides a general-purpose C++ implementation for Feynman integrals with arbitrary underlying geometries. 

\section{Amplitudes}
\subsection{Integrand}
In this section, we introduce the computation of the integrand for two-loop six-point QCD planar amplitudes.

Suppressing  coupling factors, the colour decomposition of an $n$-gluon two-loop amplitude reads~\cite{Dalgleish:2020mhd}\begin{align}\mathcal A_n^{(2)}={}&N_c^2\sum_{\sigma\in S_n/Z_n}\mathrm{Tr}\!\left(T^{a_{\sigma(1)}}\cdots T^{a_{\sigma(n)}}\right)A_{n;1}^{(2)}\!\left(\sigma(1),\ldots,\sigma(n)\right)\nonumber\\&+N_c\sum_{r=3}^{\lfloor n/2\rfloor+1}\sum_{\sigma\in S_n/\mathcal P_{n:r}}\mathrm{Tr}\!\left(T^{a_{\sigma(1)}}\cdots T^{a_{\sigma(r-1)}}\right)\mathrm{Tr}\!\left(T^{a_{\sigma(r)}}\cdots T^{a_{\sigma(n)}}\right)\nonumber\\[-2pt]&\hspace{22mm}\times A_{n;r}^{(2)}\!\left(\sigma(1),\ldots,\sigma(r-1);\sigma(r),\ldots,\sigma(n)\right)+\mathcal O(N_c^0).\label{eq:two-loop-colour-decomposition}\end{align}Here $\mathcal P_{n:r}$ removes cyclic permutations within the two traces and the exchange of traces of equal length. The terms of order $N_c^0$ contain triple-trace structures and a subleading single-trace contribution. The functions $A_{n;\lambda}^{(2)}$ are colour-stripped partial amplitudes, and the coefficient $A_{n;1}^{(2)}$ is the planar leading-colour partial amplitude.  The colour generators are normalised by,
\begin{equation}
  \mathrm{Tr}(T^aT^b)=\delta^{ab},\qquad
  f^{abc}=\mathrm{Tr}(T^aT^bT^c)-\mathrm{Tr}(T^aT^cT^b).
  \label{eq:colour-normalisation}
\end{equation}

The central result of this paper is the numeric computation of $A_{6;1}^{(2)}(1^{h_1},\ldots,6^{h_6})$ for all eight independent helicity configurations, retaining the complete dependence on $\rho=N_f/N_c$.


We use the package QGRAF~\cite{Nogueira:1991ex} to generate the integrand of two-loop six-point QCD amplitudes, and extract the leading-colour terms.  The pure-gluon contribution is generated from the QCD Feynman rules, including three- and four-gluon vertices and Faddeev--Popov ghosts. For the flavour-dependent terms we include massless fundamental Dirac quarks.

The colour algebra is carried out, and the coefficient of the required power of $N_c$ multiplying $\mathrm{Tr}(T^{a_1}\cdots T^{a_6})$ is selected. For the pure Yang--Mills two-loop contribution, QGRAF generates $1046760$ connected diagrams before the target-colour projection. After removing scaleless tadpoles, massless vacuum bridges and on-shell external self-energy insertions, and selecting the planar single-trace coefficient, $28041$ diagrams remain. 

The quark contribution is organised by the number of closed fundamental-fermion cycles. In the planar leading-colour single-trace amplitude considered here, the two-loop terms are proportional to $N_c^2$, $N_cN_f$ and $N_f^2$. The corresponding QGRAF inventories contain $9618$ diagrams in the $N_cN_f$ sector and $612$ diagrams in the $N_f^2$ sector after the same target-colour projection. At one loop, $219$ diagrams contribute to the $N_f$ term. 

We contract the gluonic Lorentz tensors with four-dimensional external helicity polarisations and evaluate the closed-quark-loop Dirac traces, keeping the internal spin dimension $D_s$ symbolic throughout. After assembling the numerators, we set $D_s=D=4-2\epsilon$ for the HV scheme.

The graph-level construction is checked against tree amplitudes, independent cuts in $D$ dimensions. We compare two independent three-propagator cuts of the graph-based integrand with the corresponding products of tree amplitudes. The tests include loop momenta with nonzero extra-dimensional components. These checks constrain the numerator before integration and are kept separate from the integrated Ward tests discussed in section~\ref{sec:verifications}.

\begin{figure}[t]
\centering
\begin{minipage}[t]{0.48\textwidth}
\centering
\begin{tikzpicture}[scale=0.82, every node/.style={font=\small},
  gluon/.style={decorate,decoration={snake,amplitude=1.1mm,segment length=3mm},line width=0.55pt}]
  \coordinate (v1) at (0,1.6);
  \coordinate (v2) at (1.35,1.6);
  \coordinate (v3) at (2.7,1.6);
  \coordinate (v4) at (2.7,0);
  \coordinate (v5) at (1.35,0);
  \coordinate (v6) at (0,0);
  \draw[gluon] (v1)--(v2)--(v3)--(v4)--(v5)--(v6)--(v1);
  \draw[gluon] (v2)--(v5);
  \foreach \v in {v1,v2,v3,v4,v5,v6} \fill (\v) circle (1.25pt);
  \draw[gluon] (-0.8,2.25)--(v1) node[pos=0,left] {$p_1$};
  \draw[gluon] (1.35,2.45)--(v2) node[pos=0,above] {$p_2$};
  \draw[gluon] (3.5,2.25)--(v3) node[pos=0,right] {$p_3$};
  \draw[gluon] (3.5,-0.65)--(v4) node[pos=0,right] {$p_4$};
  \draw[gluon] (1.35,-0.85)--(v5) node[pos=0,below] {$p_5$};
  \draw[gluon] (-0.8,-0.65)--(v6) node[pos=0,left] {$p_6$};
\end{tikzpicture}

{\small (a) Pure-gluon planar topology}
\end{minipage}\hfill
\begin{minipage}[t]{0.48\textwidth}
\centering
\begin{tikzpicture}[scale=0.82, every node/.style={font=\small},
  fermion/.style={postaction={decorate},decoration={markings,mark=at position 0.125 with {\arrow{Stealth}}},line width=0.65pt},
  gluon/.style={decorate,decoration={snake,amplitude=1.1mm,segment length=3mm},line width=0.55pt}]
  \coordinate (a1) at (0,1);
  \coordinate (a2) at (0.8,1.8);
  \coordinate (a3) at (0.8,0.2); \coordinate (a4) at (1.6,1);
  \coordinate (b1) at (3.4,1.8);
  \coordinate (b2) at (4.2,1);
  \coordinate (b3) at (3.4,0.2); \coordinate (b4) at (2.6,1);
  \draw[fermion] (a1)--(a2)--(a4)--(a3)--(a1);
  \draw[fermion] (b1)--(b2)--(b3)--(b4)--(b1);
  \draw[gluon] (a4)--(b4);
  \foreach \v in {a1,a2,a3,a4,b1,b2,b3,b4} \fill (\v) circle (1.25pt);
  \draw[gluon] (-0.7,1)--(a1) node[pos=0,left] {$p_2$};
  \draw[gluon] (0.8,2.5)--(a2) node[pos=0,above] {$p_3$};
  \draw[gluon] (0.8,-0.5)--(a3) node[pos=0,below] {$p_1$};
  \draw[gluon] (3.4,2.5)--(b1) node[pos=0,above] {$p_4$};
  \draw[gluon] (4.9,1)--(b2) node[pos=0,right] {$p_5$};
  \draw[gluon] (3.4,-0.5)--(b3) node[pos=0,below] {$p_6$};
\end{tikzpicture}

{\small (b) Two closed quark cycles ($N_f^2$)}
\end{minipage}
\caption{Representative planar two-loop six-gluon topologies. Wavy lines denote gluons and directed solid lines denote fundamental quarks. The second topology contains two independent closed quark cycles and illustrates the quadratic flavour contribution.}
\label{fig:representative-diagrams}
\end{figure}
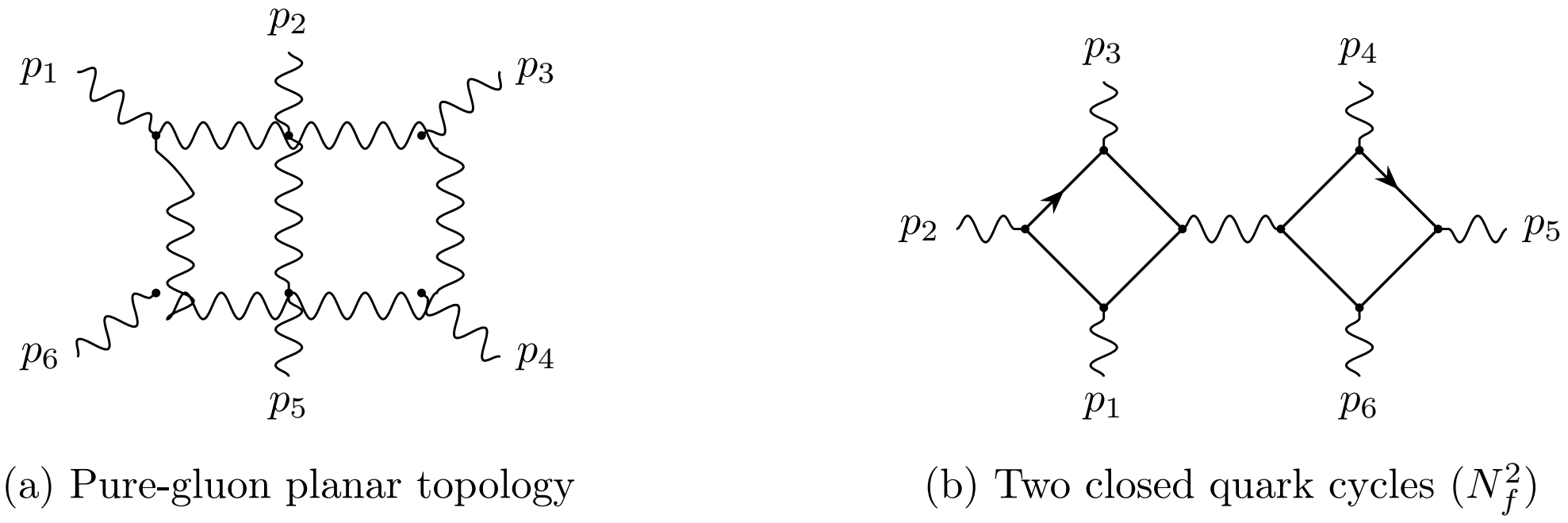

Figure~\ref{fig:representative-diagrams} shows two representative planar topologies included in the calculation. The first is a purely gluonic two-loop graph, while the second contains two closed fundamental-quark cycles connected by a gluon and contributes to the quadratic flavour sector. They illustrate the two types of internal structure relevant to the flavour decomposition.

\subsection{IBP reduction}

After contracting the Lorentz and Dirac structures, we express the
amplitudes in terms of scalar Feynman integrals with integer
propagator powers and irreducible scalar products.
These integrals are mapped onto the integral families introduced
in section~\ref{sec:integral_families} through exact affine transformations
of the loop momenta, consisting of integer unimodular transformations
and shifts by external momenta, together with permutations of the
external legs.
The mapping keeps track of the signs and powers of the propagators
as well as any loop-independent factors.
The same transformations are applied to the numerator scalar products,
allowing diagrams with different loop-momentum routings to share
the same IBP reduction tables while retaining their respective
numerator structures.

We perform integration-by-parts (IBP) reductions using the packages
\textsc{Kira}~\cite{Maierhofer:2017gsa,Klappert:2020nbg,Lange:2025kira}
and \textsc{FIRE}~\cite{Smirnov:2019qkx,Smirnov:2023fire65,Smirnov:2025fire7}.
We use existing reductions wherever available and perform additional
reductions for integral targets not covered by them.
The resulting master integrals are subsequently expressed in terms
of pure integrals satisfying canonical differential
equations~\cite{Henn:2013pwa}.
For the planar two-loop six-point integral families, we adopt
the pure integral bases constructed in
refs.~\cite{Henn:2024sixpoint,Abreu:2024sixpoint,
Henn:2025space,Liu:2026sixpoint}.

After IBP reduction and the subsequent change of integral basis,
the $L$-loop colour-ordered amplitude takes the form
\begin{equation}
    \mathcal{A}^{(L)}(\boldsymbol{x},\epsilon)
    =
    \sum_a C_a^{(L)}(\boldsymbol{x},\epsilon)
    J_a^{(L)}(\boldsymbol{x},\epsilon),
    \qquad L=1,2,
    \label{eq:amplitude-ut-decomposition}
\end{equation}
where $J_a^{(L)}$ are pure integrals and $C_a^{(L)}$ are rational or algebraic
functions of the kinematic variables and $\epsilon$. 

In the present calculation, the IBP reduction is performed at
selected phase-space points in the physical scattering region.
The external kinematic invariants are specialised to rational
numbers, while the space-time dimension $D=4-2\epsilon$ remains
symbolic. The reduction coefficients are thus obtained as exact
rational functions of $D$, substantially reducing the algebraic
complexity of the reduction problem compared with generic
six-point kinematics.

At two loops, the HB and DP families, together with their
dihedral permutations, give a common spanning set of
5628 pure integrals for all helicity configurations.
The pure integrals are left unevaluated at this stage.
The representation in eq.~\eqref{eq:amplitude-ut-decomposition}
therefore separates the determination of the amplitude coefficients
from the evaluation of the integrals, providing a common starting
point for both the numerical evaluation and the symbol analysis
of the amplitudes.

\subsection{UV and IR regularizations}

We expand the colour-ordered amplitude in the planar coupling
\begin{equation}
  a=\frac{N_c\alpha_s}{4\pi},\qquad \rho=\frac{N_f}{N_c},
\end{equation}
and write the bare partial amplitude as
\begin{equation}
  \mathcal{A}_{\mathrm{bare}}
   =g_0^4\left[
       \mathcal{A}^{(0)}
       +a_0\,\mathcal{B}^{(1)}
       +a_0^2\,\mathcal{B}^{(2)}
       +\mathcal{O}(a_0^3)\right],
  \label{eq:bare-expansion}
\end{equation}
where common scale and loop-measure factors are understood in the definition of $a_0$. The two-loop coefficient is a polynomial in the flavour ratio,
\begin{equation}
  \mathcal{B}^{(2)}
   =\mathcal{B}^{(2)}_0
    +\rho\,\mathcal{B}^{(2)}_1
    +\rho^2\,\mathcal{B}^{(2)}_2,\qquad
  \mathcal{B}^{(1)}
   =\mathcal{B}^{(1)}_0+\rho\,\mathcal{B}^{(1)}_1 .
  \label{eq:flavour-expansion}
\end{equation}
The subscript denotes the coefficient of the indicated power of $\rho$, not the loop order. We use the pure Yang--Mills results obtained at the same phase-space points and compute the flavour-dependent terms from the quark-loop integrands.

The bare coupling is converted to the renormalised coupling in the $\overline{\mathrm{MS}}$ scheme. In the leading-colour normalisation used here, the beta-function coefficients are
\begin{equation}
  \beta_0=\frac{11}{3}-\frac{2}{3}\rho,\qquad
  \beta_1=\frac{34}{3}-\frac{13}{3}\rho .
  \label{eq:beta-coefficients}
\end{equation}
For six external gluons the ultraviolet-renormalised coefficients are
\begin{align}
  \mathcal{A}^{(1)}
   &=\mathcal{B}^{(1)}
      -\frac{2\beta_0}{\epsilon}\mathcal{A}^{(0)},\nonumber\\
  \mathcal{A}^{(2)}
   &=\mathcal{B}^{(2)}
      -\frac{3\beta_0}{\epsilon}\mathcal{B}^{(1)}
      +\left(\frac{3\beta_0^2}{\epsilon^2}
             -\frac{\beta_1}{\epsilon}\right)\mathcal{A}^{(0)} .
  \label{eq:uv-renormalisation}
\end{align}
The flavour dependence of the counterterms is included before the infrared subtraction. In particular, the terms proportional to $\rho$ in the renormalised two-loop amplitude receive contributions both from the quark-loop diagrams and from the $N_f$ dependence of the counterterms acting on the pure-gluon amplitude.

The infrared singularities are subtracted using Catani's colour-ordered operators in the same coupling and phase convention. We define the finite remainders of amplitudes as
\begin{align}
  \mathcal{H}^{(1)}
   &=\mathcal{A}^{(1)}-\mathbf{I}^{(1)}(\epsilon)\mathcal{A}^{(0)},\nonumber\\
  \mathcal{H}^{(2)}
   &=\mathcal{A}^{(2)}
     -\mathbf{I}^{(1)}(\epsilon)\mathcal{A}^{(1)}
     -\mathbf{I}^{(2)}(\epsilon)\mathcal{A}^{(0)} .
  \label{eq:catani-subtraction}
\end{align}
The operators include the full dependence on $\rho$, the gamma-function prefactors, and the finite constants required by the chosen Catani convention. We use the six-point specialisation of the operator formulae in \cite{Catani:1998nv,Abreu:2019odu,Becher:2009cu}. In the present normalisation they are written as
\begin{align}
  \mathbf{I}^{(1)}(\epsilon)
   &=-\frac{e^{\gamma_E\epsilon}}{\Gamma(1-\epsilon)}
      \left(\frac{1}{\epsilon^2}+\frac{\beta_0}{2\epsilon}\right)
      \sum_{i=1}^{6}e^{\epsilon L_i},\nonumber\\
  \mathbf{I}^{(2)}(\epsilon)
   &=-\frac12\bigl(\mathbf{I}^{(1)}(\epsilon)\bigr)^2
     -\frac{\beta_0}{\epsilon}\mathbf{I}^{(1)}(\epsilon)
     +\frac{N(\epsilon)}{N(2\epsilon)}
       \left(\frac{\beta_0}{\epsilon}+K\right)
       \mathbf{I}^{(1)}(2\epsilon)
     +\frac{6H_gN(\epsilon)}{\epsilon},
  \label{eq:catani-operators}
\end{align}
where
\begin{align}
  N(\epsilon)&=\frac{e^{\gamma_E\epsilon}}{\Gamma(1-\epsilon)},&
  L_i&=\log\frac{\mu^2}{-s_{i,i+1}-i0},\nonumber\\
  K&=\frac{67}{9}-\frac{\pi^2}{3}-\frac{10}{9}\rho,&
  H_g&=\frac{\zeta_3}{2}+\frac{5}{12}+\frac{11\pi^2}{144}
       -\left(\frac{\pi^2}{72}+\frac{89}{108}\right)\rho
       +\frac{5}{27}\rho^2 .
  \label{eq:catani-constants}
\end{align}
The logarithms of adjacent invariants are continued with the Feynman $+i0$ prescription. The scale is fixed to $\mu^2=1$.

For six-gluon helicity configurations with a non-vanishing tree amplitude, the results may be divided by the corresponding tree amplitude when presenting dimensionless remainders. The all-plus and one-minus tree amplitudes vanish, and the finite remainders in the main text are therefore quoted at amplitude level for every helicity. In the Laurent tables of appendix~\ref{app:numerical-laurent}, we instead divide by the lowest-order nonzero amplitude, using the pure-gluon one-loop coefficient for the two tree-zero sectors.

The infrared-subtracted amplitudes are constructed using
the pure integral representation introduced in
eq.~\eqref{eq:amplitude-ut-decomposition}.
The finite remainders are obtained by inserting the Laurent
expansions of the pure integrals and extracting the coefficients
of $\epsilon^0$ in $\mathcal{H}^{(L)}$.
In particular, the double pole in $\mathbf{I}^{(1)}(\epsilon)$
requires the one-loop amplitude through
$\mathcal{O}(\epsilon^2)$ for the finite two-loop subtraction.
Both the numerical values and the ordinary symbols of the
finite remainders are obtained from this representation.
The numerical results retain the period contributions that
are absent from the ordinary symbol.

\subsection{Numerical results}

We evaluate the planar leading-colour one- and two-loop six-gluon QCD amplitudes numerically for all eight independent helicity configurations in eq.~\eqref{eq:helicity-list}, retaining the complete dependence on the flavour ratio $\rho=N_f/N_c$. Results are presented at the physical reference point P1 and at the nearby point P2 introduced in section~2.1. We assemble the bare partial amplitudes $\mathcal{B}^{(L)}$ in the pure-integral bases of eq.~\eqref{eq:amplitude-ut-decomposition} with exact rational coefficients in $D=4-2\epsilon$, apply the ultraviolet counterterms of eq.~\eqref{eq:uv-renormalisation} to obtain the renormalised amplitudes $\mathcal{A}^{(L)}$, and construct the Catani-subtracted finite remainders $\mathcal{H}^{(L)}$ via eqs.~\eqref{eq:catani-subtraction}--\eqref{eq:catani-constants}. The one-loop amplitudes are evaluated through $\mathcal{O}(\epsilon^2)$, as needed for the finite two-loop infrared subtraction, and the two-loop amplitudes through $\mathcal{O}(\epsilon^0)$.

\paragraph{Evaluation of the pure integrals.}
At the physical reference point P1 and the nearby point P2, the one- and two-loop pure integrals entering the amplitude tables below are obtained by transforming AMFlow~\cite{Liu:2022chg} evaluations with the Feynman $+i0$ propagator prescription of eq.~\eqref{eq:families-scalar} to the canonical bases of section~\ref{sec:integral_families}. Relative to the native measure $d^D\ell/(i\pi^{D/2})$ per loop, the $\overline{\mathrm{MS}}$ factor $e^{L\gamma_E\epsilon}$ is absorbed into the canonical pure integrals $J_a^{(L)}$, which are regular at $\epsilon=0$. Once boundary values at P1 are available, two-loop pure integrals at nearby physical points, such as P2, can also be evaluated by integrating the canonical differential equations~\eqref{eq:families-canonical} with \textsc{CHESS}~\cite{LiuZhang:CHESS} via Chebyshev--Lobatto collocation, advancing order by order in $\epsilon$. Because the factor $e^{L\gamma_E\epsilon}$ is independent of the kinematics, this normalisation is preserved automatically under transport. To bypass a Gram-determinant zero on the straight segment connecting P1 to P2, the integration contour in momentum-twistor space is deformed into the upper half-plane of the path parameter, and the algebraic square roots are continued smoothly along the path.

\begin{figure}[t]
 \centering
 \includegraphics[width=\textwidth]{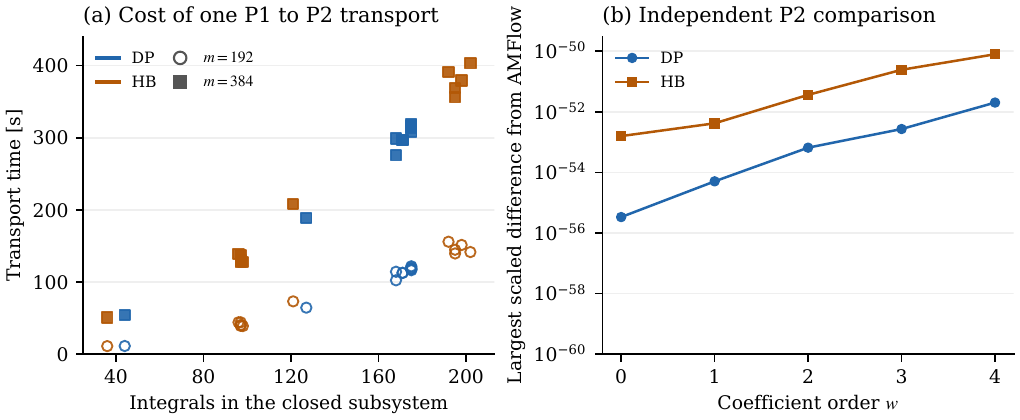}
 \caption{Runtime and precision of the \textsc{CHESS} transport of the two-loop pure integrals from P1 to P2. (a) Propagation times for the $24$ closed DP and HB subsystems at Chebyshev degrees $m=192$ (open circles) and $m=384$ (filled squares), transporting all five expansion orders $\epsilon^0$ through $\epsilon^4$ together; each timing sums the four propagation segments on a single Wolfram kernel, excluding boundary evaluation and path preparation. (b) Largest scaled difference $\delta_{a,w}$ in eq.~\eqref{eq:chess-error} relative to independent AMFlow evaluations at P2 for each expansion order $w$, maximised over the twelve dihedral orderings and retained integrals of each family.}
 \label{fig:chess-transport}
\end{figure}

As an independent cross-check of the transport and analytic continuation, we propagate the closed DP and HB two-loop subsystems across all twelve dihedral orderings from P1 to P2 ($3523$ pure integrals through $\mathcal{O}(\epsilon^4)$, excluding the DP $F_4$ top sector, corresponding to $17615$ complex coefficients) and compare against direct AMFlow evaluations at P2. Integrating in $100$-digit arithmetic with Chebyshev degrees $m=192$ and $m=384$, we quantify the endpoint agreement by the scaled difference
\begin{equation}
 \delta_{a,w}=
 \frac{\left|f^{\mathrm{CHESS}}_{a,w}(\mathrm{P2})-
                    f^{\mathrm{AMFlow}}_{a,w}(\mathrm{P2})\right|}
      {\max\!\left(1,\left|f^{\mathrm{AMFlow}}_{a,w}(\mathrm{P2})\right|\right)},
 \label{eq:chess-error}
\end{equation}
where $f_{a,w}$ denotes the $\mathcal{O}(\epsilon^w)$ coefficient of the pure integral $a$ with its algebraic basis prefactor factored out. At $m=384$, the largest scaled difference is $2.01\times10^{-52}$ for the DP subsystems and $7.88\times10^{-51}$ for the HB subsystems (with a maximum relative difference of $9.07\times10^{-53}$ over the $12936$ coefficients with magnitude above $10^{-40}$), while the maximum scaled difference between the $m=192$ and $m=384$ endpoints (normalised by $\max(1,|f_{192}|)$) is at most $1.71\times10^{-55}$. Across the $24$ closed subsystems, each degree-$384$ transport takes between $51$ and $403$ seconds; in particular, the complete $202$-integral HB system is propagated through $\mathcal{O}(\epsilon^4)$ in $403$ seconds, with a maximum scaled difference of $7.72\times10^{-53}$ from AMFlow. Figure~\ref{fig:chess-transport} summarises the runtime and precision of this cross-check.

\paragraph{Amplitude assembly.}
Substituting the evaluated pure integrals $J_a^{(L)}$ into eq.~\eqref{eq:amplitude-ut-decomposition} yields the bare partial amplitudes $\mathcal{B}^{(L)}$ in the convention of eq.~\eqref{eq:bare-expansion}. Relative to the native loop measure of eq.~\eqref{eq:families-scalar}, this convention carries an overall factor $i^L e^{L\gamma_E\epsilon}$: since $e^{L\gamma_E\epsilon}$ is already absorbed into $J_a^{(L)}$ in both the AMFlow evaluations and the \textsc{CHESS} transport, the remaining loop phase $i^L$ is included in the rational coefficients $C_a^{(L)}$. When performing the ultraviolet renormalisation of eq.~\eqref{eq:uv-renormalisation} and Catani subtraction of eqs.~\eqref{eq:catani-subtraction}--\eqref{eq:catani-constants}, we set $\mu^2=1$ and evaluate the adjacent-channel logarithms $L_i$ in eq.~\eqref{eq:catani-constants} on the causal branch consistent with the physical-region pure integrals.

For each helicity configuration, we expand the bare and ultraviolet-renormalised amplitudes and their finite remainders in powers of $\rho=N_f/N_c$ and $\epsilon$,
\begin{equation}
\begin{aligned}
 \mathcal{B}^{(L)}(\epsilon,\rho)
 &=\sum_{j=0}^{L}\rho^j\,\mathcal{B}^{(L,j)}(\epsilon)
  =\sum_{j=0}^{L}\rho^j\sum_{k=-2L}^{k_{\max}} b^{(L,j)}_{k}\,\epsilon^k
   +\mathcal{O}(\epsilon^{k_{\max}+1}), \\
 \mathcal{A}^{(L)}(\epsilon,\rho)
 &=\sum_{j=0}^{L}\rho^j\,\mathcal{A}^{(L,j)}(\epsilon)
  =\sum_{j=0}^{L}\rho^j\sum_{k=-2L}^{k_{\max}} a^{(L,j)}_{k}\,\epsilon^k
   +\mathcal{O}(\epsilon^{k_{\max}+1}), \\
 \mathcal{H}^{(L)}(\epsilon,\rho)
 &=\sum_{j=0}^{L}\rho^j\,\mathcal{H}^{(L,j)}(\epsilon)
  =\sum_{j=0}^{L}\rho^j\sum_{k=0}^{k_{\max}} h^{(L,j)}_{k}\,\epsilon^k
   +\mathcal{O}(\epsilon^{k_{\max}+1}),
\end{aligned}
 \label{eq:numerical-expansion}
\end{equation}
where $k_{\max}=2$ at one loop ($L=1$) and $k_{\max}=0$ at two loops ($L=2$). When specifying a particular helicity configuration $h$, we attach $h$ as a subscript (for example $\mathcal{A}^{(L,j)}_h$ and $b^{(L,j)}_{h,k}$).

Tables~\ref{tab:finite-P1} and~\ref{tab:finite-P2} present the one- and two-loop finite-remainder coefficients $h^{(L,j)}_0$ at P1 and P2 for all eight helicities. All entries are quoted directly for the partial amplitudes without dividing by the tree amplitude, so that the all-plus and one-minus configurations, whose tree amplitudes vanish, are presented on the same footing as the MHV and NMHV sectors. The $j=0$ columns give the pure Yang--Mills remainders, while the $j=1,2$ columns give the coefficients of $\rho$ and $\rho^2$.

The tables display nine significant digits, while the accompanying CSV file provides $30$-significant-digit values. The benchmark values at P1 and P2 are assembled from $60$-digit AMFlow inputs; the supplementary scalar integrals were recomputed with an $80$-digit precision goal, and the closed two-loop subsystems were also cross-checked by \textsc{CHESS} transport to P2. Substituting the accompanying pure-integral values reproduces the Laurent coefficients in the CSV file to its quoted precision. Further checks are detailed in section~\ref{sec:verifications}: across all helicities and flavour powers, the infrared poles cancel to below $1.2\times10^{-62}$, and the analytic pure-gluon two-loop all-plus remainder of ref.~\cite{Dunbar:2016gjb} reproduces the $30$-significant-digit CSV entry at each point after matching subtraction conventions.

\begin{table}[t]
\centering
\scriptsize
\setlength{\tabcolsep}{3pt}
\begin{tabular}{clrrrrr}
\toprule
Helicity & & $h^{(1,0)}_{0}$ & $h^{(1,1)}_{0}$ & $h^{(2,0)}_{0}$ & $h^{(2,1)}_{0}$ & $h^{(2,2)}_{0}$\\
\midrule
$++++++$ & $\mathrm{Re}$ & $0.788206073$ & $-0.788206073$ & $20.4516712$ & $-31.1576867$ & $8.50572650$\\
 & $\mathrm{Im}$ & $-2.64357180$ & $2.64357180$ & $64.2454984$ & $-68.9397974$ & $12.6703466$\\
\addlinespace[2pt]
$-+++++$ & $\mathrm{Re}$ & $-0.0792585756$ & $0.0792585756$ & $3.43661639$ & $-4.17377960$ & $0.691903306$\\
 & $\mathrm{Im}$ & $-0.167132293$ & $0.167132293$ & $1.42290271$ & $-0.844464225$ & $0.0157233895$\\
\addlinespace[2pt]
$--++++$ & $\mathrm{Re}$ & $-202.140202$ & $73.2591118$ & $5555.56018$ & $-2029.31599$ & $182.050159$\\
 & $\mathrm{Im}$ & $-375.510786$ & $45.0339450$ & $2003.83721$ & $496.129838$ & $-194.793064$\\
\addlinespace[2pt]
$-+-+++$ & $\mathrm{Re}$ & $0.0524828032$ & $-0.0354238370$ & $-2.69340921$ & $1.36757702$ & $-0.171430925$\\
 & $\mathrm{Im}$ & $0.255512398$ & $-0.0435276691$ & $-2.30726626$ & $0.0981798372$ & $0.0698953702$\\
\addlinespace[2pt]
$-++-++$ & $\mathrm{Re}$ & $-17.7558872$ & $2.90560576$ & $255.383392$ & $-66.7585648$ & $-0.196825907$\\
 & $\mathrm{Im}$ & $-7.24759810$ & $-0.797031901$ & $-28.3158378$ & $53.7553377$ & $-4.29013088$\\
\addlinespace[2pt]
$---+++$ & $\mathrm{Re}$ & $2.69583382$ & $-0.551871115$ & $-29.4857906$ & $6.35991124$ & $1.20073885$\\
 & $\mathrm{Im}$ & $0.526368085$ & $0.325132305$ & $11.9835997$ & $-11.0279245$ & $1.36006756$\\
\addlinespace[2pt]
$--+-++$ & $\mathrm{Re}$ & $29.1821163$ & $-6.41561923$ & $-483.528370$ & $117.776654$ & $-4.47593311$\\
 & $\mathrm{Im}$ & $18.0193148$ & $-0.368028626$ & $101.974311$ & $-110.249141$ & $18.1350852$\\
\addlinespace[2pt]
$-+-+-+$ & $\mathrm{Re}$ & $0.857497462$ & $-0.0505796054$ & $-4.61637309$ & $-1.33009105$ & $0.228358873$\\
 & $\mathrm{Im}$ & $-0.805889845$ & $0.175830449$ & $16.1351314$ & $-5.32238206$ & $0.213976898$\\
\bottomrule
\end{tabular}
\caption{Finite one- and two-loop remainders at P1. Each pair of rows gives the real and imaginary parts of the coefficient $h^{(L,j)}_0$ in eq.~\eqref{eq:numerical-expansion}. The second superscript labels the power of $\rho=N_f/N_c$; the $\rho^0$ columns are the pure Yang--Mills results. No division by a tree or one-loop amplitude is made.}
\label{tab:finite-P1}
\end{table}

\begin{table}[t]
\centering
\scriptsize
\setlength{\tabcolsep}{3pt}
\begin{tabular}{clrrrrr}
\toprule
Helicity & & $h^{(1,0)}_{0}$ & $h^{(1,1)}_{0}$ & $h^{(2,0)}_{0}$ & $h^{(2,1)}_{0}$ & $h^{(2,2)}_{0}$\\
\midrule
$++++++$ & $\mathrm{Re}$ & $1.35011389$ & $-1.35011389$ & $7.20532202$ & $-29.4428926$ & $18.8164905$\\
 & $\mathrm{Im}$ & $-5.15421612$ & $5.15421612$ & $144.332403$ & $-147.012010$ & $18.2802463$\\
\addlinespace[2pt]
$-+++++$ & $\mathrm{Re}$ & $-0.188535222$ & $0.188535222$ & $4.28465881$ & $-5.28308600$ & $1.16872455$\\
 & $\mathrm{Im}$ & $-0.242203624$ & $0.242203624$ & $2.14383010$ & $-1.02643060$ & $-0.655590573$\\
\addlinespace[2pt]
$--++++$ & $\mathrm{Re}$ & $-156.662630$ & $88.6475364$ & $8027.54358$ & $-2812.91548$ & $85.0234688$\\
 & $\mathrm{Im}$ & $-536.725065$ & $25.6278481$ & $4430.72562$ & $673.864572$ & $-246.421000$\\
\addlinespace[2pt]
$-+-+++$ & $\mathrm{Re}$ & $-0.0962960250$ & $0.0117845636$ & $1.57190763$ & $-0.267895542$ & $-0.0199294899$\\
 & $\mathrm{Im}$ & $-0.0439082723$ & $-0.00853290656$ & $-0.368695975$ & $0.405648037$ & $-0.0267313087$\\
\addlinespace[2pt]
$-++-++$ & $\mathrm{Re}$ & $-24.3135718$ & $2.17632405$ & $350.745963$ & $-69.9164850$ & $-2.72788980$\\
 & $\mathrm{Im}$ & $-13.5362596$ & $-1.61387698$ & $-31.9011847$ & $89.3066814$ & $-1.45087064$\\
\addlinespace[2pt]
$---+++$ & $\mathrm{Re}$ & $-0.240119086$ & $0.124507967$ & $14.9132778$ & $-5.59297512$ & $0.273043911$\\
 & $\mathrm{Im}$ & $-1.20532635$ & $0.0832558893$ & $12.5565594$ & $0.263768871$ & $-0.321306026$\\
\addlinespace[2pt]
$--+-++$ & $\mathrm{Re}$ & $40.0472410$ & $-12.0334876$ & $-1204.92172$ & $338.011986$ & $-3.96746261$\\
 & $\mathrm{Im}$ & $64.0555620$ & $-0.504120075$ & $-260.769011$ & $-183.758719$ & $32.3766643$\\
\addlinespace[2pt]
$-+-+-+$ & $\mathrm{Re}$ & $0.420120271$ & $-0.0167596449$ & $-4.30416937$ & $-0.0202910223$ & $0.0432937802$\\
 & $\mathrm{Im}$ & $-0.0882048804$ & $0.0404589734$ & $4.26492821$ & $-1.87512555$ & $0.0336884457$\\
\bottomrule
\end{tabular}
\caption{Finite one- and two-loop remainders at P2. Each pair of rows gives the real and imaginary parts of the coefficient $h^{(L,j)}_0$ in eq.~\eqref{eq:numerical-expansion}. The second superscript labels the power of $\rho=N_f/N_c$; the $\rho^0$ columns are the pure Yang--Mills results. No division by a tree or one-loop amplitude is made.}
\label{tab:finite-P2}
\end{table}

As an explicit example from table~\ref{tab:finite-P1}, the two-loop all-plus finite remainder at P1 reads
\begin{align}
 \mathcal H^{(2)}_{++++++}\big|_{\epsilon^0,\mathrm{P1}}
 ={}&20.4516712+64.2454984\,i\nonumber\\
 &+\rho\,(-31.1576867-68.9397974\,i)\nonumber\\
 &+\rho^2\,(8.50572650+12.6703466\,i).
 \label{eq:p1-allplus-hard-numeric}
\end{align}
At one loop, the all-plus and one-minus amplitudes satisfy $h^{(1,1)}_{0}=-h^{(1,0)}_{0}$ at both points, so their finite remainders are proportional to $1-\rho$. At two loops, a non-vanishing $\rho^2$ contribution appears, as illustrated above.

To facilitate comparison of the infrared pole structure across helicities, appendix~\ref{app:numerical-laurent} adopts the normalisation of ref.~\cite{Badger:2017jhk} and divides the bare two-loop amplitude by its lowest-order non-vanishing pure-gluon amplitude,
\begin{equation}
 \mathcal N_h=\begin{cases}
  \mathcal A_h^{(0)},&\text{MHV and NMHV},\\
  b^{(1,0)}_{h,0},&h=++++++\text{ or }-+++++,
 \end{cases}
 \label{eq:numerical-normalization}
\end{equation}
whose numerical values are listed in table~\ref{tab:numeric-normalizations}. The same reference factor $\mathcal N_h$ is applied to every power of $\rho$. In terms of $\widehat b^{(2,j)}_{h,k}=b^{(2,j)}_{h,k}/\mathcal N_h$, the universal leading pure-gluon poles in our coupling convention are
\begin{equation}
 \widehat b^{(2,0)}_{h,-4}=18\quad(\text{MHV and NMHV}),
 \qquad
 \widehat b^{(2,0)}_{h,-2}=-6\quad(h=++++++, -+++++),
 \label{eq:numerical-leading-poles}
\end{equation}
with no $\epsilon^{-4}$ or $\epsilon^{-3}$ poles in the all-plus and one-minus sectors. These leading poles are reproduced at both points, while the complete bare two-loop Laurent expansions through $\mathcal{O}(\epsilon^0)$ are tabulated in appendix~\ref{app:numerical-laurent}.

\begin{table}[t]
\centering\small
\setlength{\tabcolsep}{5pt}
\begin{tabular}{clrr}
\toprule
Helicity & & $\mathcal N_h(\mathrm{P1})$ & $\mathcal N_h(\mathrm{P2})$\\
\midrule
$++++++$ & $\mathrm{Re}$ & $0.788206073$ & $1.35011389$\\
 & $\mathrm{Im}$ & $-2.64357180$ & $-5.15421612$\\
\addlinespace[2pt]
$-+++++$ & $\mathrm{Re}$ & $-0.0792585756$ & $-0.188535222$\\
 & $\mathrm{Im}$ & $-0.167132293$ & $-0.242203624$\\
\addlinespace[2pt]
$--++++$ & $\mathrm{Re}$ & $-0.849072107$ & $0.130136986$\\
 & $\mathrm{Im}$ & $17.9855787$ & $21.2636986$\\
\addlinespace[2pt]
$-+-+++$ & $\mathrm{Re}$ & $0.00290126080$ & $0.00349045379$\\
 & $\mathrm{Im}$ & $-0.0105170704$ & $0.00190533945$\\
\addlinespace[2pt]
$-++-++$ & $\mathrm{Re}$ & $0.834973792$ & $1.00719040$\\
 & $\mathrm{Im}$ & $0.357835387$ & $0.369466321$\\
\addlinespace[2pt]
$---+++$ & $\mathrm{Re}$ & $-0.137567896$ & $0.00182629996$\\
 & $\mathrm{Im}$ & $-0.0880522607$ & $0.0396871643$\\
\addlinespace[2pt]
$--+-++$ & $\mathrm{Re}$ & $-0.683366180$ & $-0.824864967$\\
 & $\mathrm{Im}$ & $-1.26087488$ & $-2.71623485$\\
\addlinespace[2pt]
$-+-+-+$ & $\mathrm{Re}$ & $-0.0394227773$ & $-0.0140238585$\\
 & $\mathrm{Im}$ & $0.0300877364$ & $0.00457500696$\\
\bottomrule\end{tabular}
\caption{Reference amplitudes used only to normalise the Laurent tables in appendix~\ref{app:numerical-laurent}. For all-plus and one-minus this is the finite pure-gluon one-loop amplitude; for MHV and NMHV it is the tree amplitude.}
\label{tab:numeric-normalizations}
\end{table}

The complete set of bare, ultraviolet-renormalised and finite-remainder coefficients, including the one-loop $\mathcal{O}(\epsilon)$ and $\mathcal{O}(\epsilon^2)$ terms entering the two-loop infrared subtraction, is tabulated in the accompanying numerical supplement. Machine-readable Laurent series and exact pure-integral decompositions retaining symbolic dependence on $\epsilon$, $N_f$ and $N_c$ are provided in the \href{https://github.com/Alice-Shimada/Gluon-2l}{Gluon-2l repository}.

\subsection{Symbology}
\label{sec:symbology}

The symbols~\cite{Goncharov:2009tja} illustrate important iterative structure of Feynman integrals and scattering amplitudes. From the numeric computation described in the previous subsections, the two-loop six-gluon planar QCD amplitudes and finite remainders are linear combinations of pure integrals. All two-loop six-point massless planar pure integrals' symbols were calculated to the weight four~\cite{Abreu:2024sixpoint,Henn:2025space}. Therefore, the amplitudes and finite remainders' symbol, with numeric prefactors, are obtained.

In this subsection, we analyse the symbols of finite remainder at each weight and at each power of $\rho=N_f/N_c$. Our convention for  symbols~\cite{Goncharov:2009tja} is
\begin{equation}
 \mathcal S(\log W)=W,\qquad
 \mathcal S(FG)=\operatorname{sh}\!\left(\mathcal S(F),\mathcal S(G)\right),
 \label{eq:symbol-map}
\end{equation}
The  prefactors for symbols are evaluated at the physical kinematic points P1 and P2. The letter counting for the symbols agree on the two points.

We follow the conventions of refs.~\cite{Henn:2025space,Liu:2026sixpoint} for the planar two-loop six-point alphabet.  The list $W_1,\ldots,W_{313}$ contains letters that are redundant in four-dimensional kinematics.  
After resolving four dimensional relations, the alphabet consists of $269$ letters~\cite{Liu:2026sixpoint}. Of these, $167$ occur in the integral space relevant to  two-loop amplitudes up to the finite $\epsilon$ order~\cite{Henn:2025space} and are denoted as $\mathcal A_{167}$. 

In this work, we find that  the finite remainders of two-loop six-gluon planar QCD amplitudes, of all helicities, contain a
smaller alphabet, $\mathcal A_\mathrm{finite}$, with the size,
\begin{equation}
 \bigl|\mathcal A_{\mathrm{finite}}\bigr|=148.
 \label{eq:hard-alphabet-size}
\end{equation}
Table~\ref{tab:symbol-support} summarize the letter counting for finite remainders, with the helicity and flavour dependence. 

\begin{table}[t]
\centering
\small
\begin{tabular}{c|rrrrr|rrrrr}
\toprule
 & \multicolumn{5}{c|}{$\rho^0$ or $\rho^1$} & \multicolumn{5}{c}{$\rho^2$}\\
Helicity & $w=1$ & $w=2$ & $w=3$ & $w=4$ & All & $w=1$ & $w=2$ & $w=3$ & $w=4$ & All\\
\midrule
$++++++$ &6&24&0&0&24&6&0&0&0&6\\
$-+++++$ &9&28&0&0&28&9&17&0&0&19\\
$--++++$ &9&26&67&72&76&9&15&0&0&15\\
$-+-+++$ &9&28&82&104&106&9&23&15&0&26\\
$-++-++$ &9&28&82&112&112&9&25&19&9&27\\
$---+++$ &9&28&84&91&95&8&8&0&0&8\\
$--+-++$ &9&28&88&136&136&9&21&19&0&25\\
$-+-+-+$ &9&28&88&142&142&9&21&25&21&25\\
\bottomrule
\end{tabular}
\caption{Number of distinct letters in each weight component of the finite-remainder symbol. The columns labelled ``All'' count the union over weights, with repeated letters counted once. The pure-gluon and linear-flavour contributions have identical letter sets, although their coefficients differ. Every entry is the same at P1 and P2; zero denotes a vanishing symbol at that weight.}
\label{tab:symbol-support}
\end{table}

The all-plus and one-minus finite-remainder symbols terminate at weight two. The latter contains four additional letters, $W_{157},\ldots,W_{160}$, associated with the three-mass-triangle roots. 


For all helicities, 
the $\rho^0$ and $\rho^1$ parts of the finite remainders contain the same set of letters. That means a single quark loop does not enlarge the letter set.

The three MHV representatives together use $124$ letters at weight four. Completing this set under cyclic rotations and reflection gives exactly the 137-letter alphabet, $\mathcal A_{137}$, found in the QCD bootstrap~\cite{Carrolo:2026qcd}. All their lower-weight terms lie in the same alphabet.

Note that the alphabet $\mathcal A_{137}$ also appears in the two-loop hexagonal Wilson loop with a Lagrangian insertion in $\mathcal N=4$ super Yang--Mills theory~\cite{Carrolo:2025wilson}.  After dihedral completion, the cluster-coordinate embeddings of ref.~\cite{Bossinger:2025cluster} cover $99$ of its $123$ letters rational in spinor variables.  

On the other hand, the NMHV amplitudes provide $11$ more letters:
\begin{equation}
 \mathcal A_{\mathrm{finite}}
 =\mathcal A_{137}\cup
 \{W_{118},W_{119},W_{167},\ldots,W_{175}\}.
 \label{eq:nmhv-alphabet-extension}
\end{equation}
This 148-letter set is closed under the dihedral transformations. The two letters $W_{118}=r_1$ and $W_{119}=r_2$ are the individual three-mass-triangle square roots. The other nine involve $r_3,r_4,r_5$, the roots of the two-mass-easy double-triangle sectors.  The five roots are defined in \eqref{eq:families-kallen-roots}. The nine double-triangle letters are from ~\cite{Henn:2025space},
\begin{eqnarray}
 W_{167} &=& \frac{s_{123}+s_{345}-r_3}{s_{123}+s_{345}+r_3},\nonumber\\
 W_{170} &=& \frac{s_{123}-s_{345}-r_3}{s_{123}-s_{345}+r_3},\nonumber\\
 W_{173} &=& \frac{s_{123}+s_{345}-2s_{12}-r_3}{s_{123}+s_{345}-2s_{12}+r_3},\nonumber\\
 W_{k+j} &=& \mathcal T^j(W_k),\qquad k\in\{167,170,173\},\quad j=1,2.
 \label{eq:double-triangle-letters}
\end{eqnarray}
The appearance of the double-triangle letters in NMHV agrees with the helicity counting of their composite cuts~\cite{Carrolo:2026qcd}.

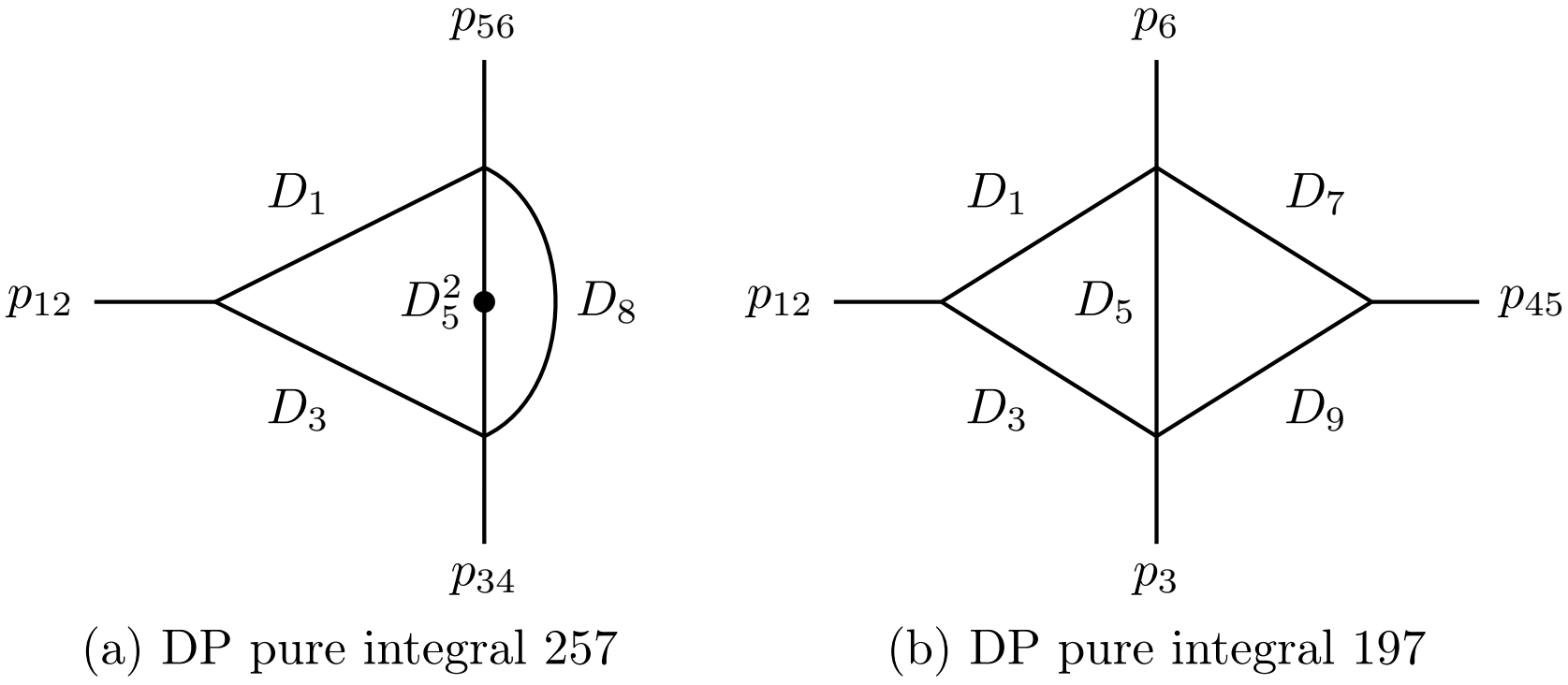
\begin{figure}[t]
\centering
\begin{tikzpicture}[scale=0.95,line width=0.8pt,every node/.style={font=\small}]
 \coordinate (a) at (0,0); \coordinate (b) at (2,1); \coordinate (c) at (2,-1);
 \draw (a)--node[above left]{$D_1$}(b);
 \draw (a)--node[below left]{$D_3$}(c);
 \draw (b)--node[left]{$D_5^2$}(c);
 \draw (b) to[bend left=65] node[right]{$D_8$}(c);
 \fill (2,0) circle (2.3pt);
 \draw (a)--(-0.9,0) node[left]{$p_{12}$};
 \draw (b)--(2,1.8) node[above]{$p_{56}$};
 \draw (c)--(2,-1.8) node[below]{$p_{34}$};
 \node at (1,-2.6) {(a) DP pure integral 257};
 \begin{scope}[xshift=7cm]
  \coordinate (a) at (-1.6,0); \coordinate (b) at (0,1); \coordinate (c) at (0,-1); \coordinate (d) at (1.6,0);
  \draw (a)--node[above left]{$D_1$}(b)--node[above right]{$D_7$}(d);
  \draw (a)--node[below left]{$D_3$}(c)--node[below right]{$D_9$}(d);
  \draw (b)--node[left]{$D_5$}(c);
  \draw (a)--(-2.4,0) node[left]{$p_{12}$};
  \draw (d)--(2.4,0) node[right]{$p_{45}$};
  \draw (b)--(0,1.8) node[above]{$p_6$};
  \draw (c)--(0,-1.8) node[below]{$p_3$};
  \node at (0,-2.6) {(b) DP pure integral 197};
 \end{scope}
\end{tikzpicture}
\caption{Representative sectors for the new letters: (a) the three-mass four-propagator sector carrying $W_{118}$, with a dot denoting a squared propagator; (b) the two-mass-easy double triangle carrying $W_{167},W_{170},W_{173}$. Relabellings give the other sectors in table~\ref{tab:new-letter-integrals}. External labels denote outgoing momentum sums.}
\label{fig:new-letter-sectors}
\end{figure}

The eleven additional NMHV letters can be tied to explicit pure integrals. Table~\ref{tab:new-letter-integrals} gives one contributing pure integral for each new letter, using the DP propagator labels defined in eq.~\eqref{eq:families-propagators}. Figure~\ref{fig:new-letter-sectors} shows the two underlying topologies. The individual triangle roots $W_{118}$ and $W_{119}$ already occur at weight three in four-propagator sectors, with a squared central propagator. The nine double-triangle letters $W_{167}$, $\ldots$, $W_{175}$ occur at weight four in five-propagator sectors.

\begin{table}[t]
\centering
\small
\begin{tabular}{ccclc}
\toprule
Letters & Permutation & DP pure integral index & Denominator & Numerator\\
\midrule
$W_{118}$ & $123456$ & 257 & $D_1D_3D_5^2D_8$ & $r_1/\epsilon$\\
$W_{119}$ & $123456$ & 249 & $D_2D_4D_5^2D_7$ & $r_2/\epsilon$\\
$W_{167},W_{170},W_{173}$ & $123456$ & 197 & $D_1D_3D_5D_7D_9$ & $r_3$\\
$W_{168},W_{171},W_{174}$ & $123456$ & 187 & $D_2D_4D_5D_6D_8$ & $r_4$\\
$W_{169},W_{172},W_{175}$ & $165432$ & 197 & $D_1D_3D_5D_7D_9$ & $r_5$\\
\bottomrule
\end{tabular}
\caption{Pure integrals carrying the additional NMHV letters. The DP pure integral indices follow the basis numbering of ref.~\cite{Liu:2026sixpoint}. Common loop-measure factors and overall basis normalisations are suppressed.} 
\label{tab:new-letter-integrals}
\end{table}

Furthermore, this correspondence is visible in the integral symbols themselves. For example, the weight-three symbol of the DP pure integral with index $257$ contains $W_1\otimes W_{159}\otimes W_{118}$, while the weight-four symbol of the integral with index 197 contains $W_1\otimes W_4\otimes W_7\otimes W_{167}$. Both words occur in the $\rho^1$ component of the finite-remainder symbol for the $-+-+-+$ helicity. 

Nineteen of the $167$ integral letters remain absent:
\begin{equation}
 \mathcal A_{167}\setminus\mathcal A_{\mathrm{finite}}
 =\{W_{52},\ldots,W_{57},W_{70},\ldots,W_{75},
      W_{123},\ldots,W_{128},W_{138}\}.
 \label{eq:absent-integral-letters}
\end{equation}
The twelve box-triangle letters $W_{52},\ldots,W_{57}$ and $W_{70},\ldots,W_{75}$ remain absent across all helicities.  They are obtained by cyclic relabellings of the two representatives~\cite{Liu:2026sixpoint}
\begin{equation}
\begin{aligned}
 W_{52} &= s_{12}s_{56} + (s_{34}-s_{12})s_{123},\\
 W_{70} &= s_{12}s_{56} + (s_{34}-s_{56})s_{123}.
\end{aligned}
\label{eq:box-triangle-letters}
\end{equation}
The six individual Levi-Civita letters $W_{123},\ldots,W_{128}$ occur in the bare weight-four symbols and cancel in the finite remainders.  Their cyclic orbit starts from~\cite{Liu:2026sixpoint}
\begin{equation}
 W_{123}=\epsilon_{1234}=4i\,\varepsilon_{\mu\nu\rho\sigma}\,p_1^\mu p_2^\nu p_3^\rho p_4^\sigma,
 \label{eq:levi-civita-letter}
\end{equation}
with the convention of eq.~\eqref{eq:epsilon1234-definition}.  The IR subtraction also removes $W_{118}$ and $W_{119}$ from MHV, while leaving them in NMHV.

As expected, the letters $W_{290},\ldots,W_{313}$ associated with the double-pentagon top sector enter the integral symbols only beyond weight four and are therefore absent from the finite remainders~\cite{Abreu:2024sixpoint,Liu:2026sixpoint}.

The position of a letter also provides interesting information. In those amplitudes, combining all weights, every first entry belongs to the nine physical channel letters,
\begin{equation}
 \{W_1,\ldots,W_9\}
 =\{s_{12},s_{23},s_{34},s_{45},s_{56},s_{61},s_{123},s_{234},s_{345}\}.
 \label{eq:physical-first-entries}
\end{equation}
The union of second-entry letters contains just 28 letters:
\begin{equation}
 \mathcal A_{2}=\{W_1,\ldots,W_9,\ W_{16},\ldots,W_{27},\
 W_{49},W_{50},W_{51},\ W_{157},\ldots,W_{160}\}.
 \label{eq:second-entry-alphabet}
\end{equation}
For both the $\rho^0$ and $\rho^1$ terms, this set is saturated by every helicity except all-plus and adjacent-minus MHV. The all-plus second entries omit $W_7,W_8,W_9$ and $W_{157},\ldots,W_{160}$; adjacent-minus MHV omits only $W_{157}$ and $W_{159}$.  
For $\rho^2$, the second-entry counts in the helicity order of table~\ref{tab:symbol-support} are $0,12,15,26,27,8,25,25$, all subsets of $\mathcal A_2$. 

At both P1 and P2, we verified that the symbols of the QCD finite remainders satisfy the Wilson-loop restrictions on pairs and triples of letters in $\{W_{10},\ldots,W_{15},\allowbreak W_{22},\ldots,W_{27}\}$, including the relations among their coefficients~\cite{Bossinger:2025cluster}.

The quadratic-flavour contribution is particularly simple. Its weight-four symbol vanishes except for the $-++-++$ and $-+-+-+$ helicities, whose symbols contain 352 and 1056 nonzero words, respectively. Even these nonzero symbols vanish after projection onto the quotient by shuffle products. The same is true of every quadratic-flavour weight-three component. Writing $\Pi_w$ for the standard projection onto indecomposable symbols~\cite{Duhr:2019polylogtools}, we obtain
\begin{equation}
 \Pi_w\,\mathcal S_w\!\left(\mathcal H^{(2)}\big|_{\rho^2}\right)=0,
 \qquad w=3,4,
 \label{eq:nf2-product-projection}
\end{equation}
for all eight helicities at both points.  The weight-three and weight-four quadratic-flavour finite-remainder symbols consist entirely of shuffle products, reflecting the factorisation of the two-quark-loop graphs into one-loop functions. 


\section{Verifications}\label{sec:verifications}
\subsection{Consistency checks}

We perform consistency checks at different stages of the calculation: the construction of the integrand, the reduction to pure integrals, and the gauge invariance and pole structure of the integrated amplitudes. We summarise the principal results below.

At the integrand level, the colour projection used for the pure-gluon diagrams is validated
against independently computed colour-ordered tree amplitudes.
For the quark-loop contributions, we verify the colour factors
through an independent contraction of the fundamental colour
tensors. All quark-loop denominator topologies already occur in the pure Yang--Mills contribution; integrals with numerators beyond the existing reduction tables were reduced separately.

Before IBP reduction, we check the pure-gluon integrand against
$D$-dimensional generalised unitarity. On cuts in two independent
three-particle channels, with non-vanishing extra-dimensional
components of the loop momenta, the cut residues agree with the
corresponding products of tree amplitudes. For the quark-loop
contributions, we evaluate the numerators on the same cut
configurations using two independent implementations of the
$D$-dimensional Clifford algebra and find agreement.

At the integrated level, gauge invariance requires the amplitude to vanish upon replacing
the polarisation vector of any external gluon by its momentum,
\begin{equation}
 \mathcal{A}^{(L)}(\ldots,\varepsilon_i,\ldots)
 \big|_{\varepsilon_i^\mu\to p_i^\mu}=0,
 \qquad i=1,\ldots,6 .
 \label{eq:ward-identity}
\end{equation}
We evaluate the left-hand side separately for each power of $\rho$,
including the pure Yang--Mills part, which tests the numerator
contractions, the relative signs of the diagrams and the assembly
of the integrated amplitudes. At one loop, eq.~\eqref{eq:ward-identity} is satisfied exactly as a rational
function of $D$ for every external leg and helicity configuration
at both phase-space points. At two loops, it is verified through
$\mathcal{O}(\epsilon^0)$ at the level of ordinary symbols,
separately for the coefficients of $\rho^0$, $\rho$ and $\rho^2$.
The UV-renormalised and IR-subtracted symbols satisfy the same
identities.

The scalar reduction coefficients are independently checked in two finite fields for all phase-space points, helicities and flavour coefficients. The comparison includes every retained scalar coefficient and provide a consistency check
of the pure-integral representation.

The universal infrared singularity structure provides a
stringent check of the integrated amplitudes. After ultraviolet
renormalisation and Catani subtraction, as specified in eqs.~\eqref{eq:uv-renormalisation}--\eqref{eq:catani-constants}, the finite remainders must be free of poles
in $\epsilon$.
 We verify this separately for every helicity configuration
and every power of $\rho$ at both phase-space points,
retaining the full flavour dependence of the beta function
and the infrared subtraction operators. These cancellations provide an amplitude-level check of the consistency between the bare coefficients, coupling renormalisation and infrared subtraction. With the numerical scalar values inserted, the largest absolute residual coefficient of a negative power in the finite remainders is below $1.2\times10^{-62}$ across both points, all helicities and all flavour powers. This checks the numerical assembly with the full period terms as well as the ordinary symbols.

The expected orders can be resolved further by flavour. Expanding the universal operators of refs.~\cite{Catani:1998nv,Abreu:2019odu,Becher:2009cu} with the six-gluon coupling counterterms gives table~\ref{tab:laurent-onsets}. We compare every pole coefficient, including the single poles and their period terms, with this prediction. All sixteen point/helicity combinations reproduce the predicted structure.

\begin{table}[t]
\centering\small
\begin{tabular}{c|ccc|ccc}
\toprule
 & \multicolumn{3}{c|}{MHV and NMHV}
 & \multicolumn{3}{c}{All-plus and one-minus}\\
Quantity & $\rho^0$ & $\rho^1$ & $\rho^2$
 & $\rho^0$ & $\rho^1$ & $\rho^2$\\
\midrule
$\mathcal B^{(1)},\mathcal A^{(1)}$ & $-2$ & $-1$ & -- & $0$ & $0$ & --\\
$\mathcal B^{(2)}$ & $-4$ & $-3$ & $0$ & $-2$ & $-2$ & $0$\\
$\mathcal A^{(2)}$ & $-4$ & $-3$ & $-2$ & $-2$ & $-2$ & $-1$\\
$\mathcal H^{(1)}$ & $0$ & $0$ & -- & $0$ & $0$ & --\\
$\mathcal H^{(2)}$ & $0$ & $0$ & $0$ & $0$ & $0$ & $0$\\
\bottomrule
\end{tabular}
\caption{Lowest nonzero power of $\epsilon$ in each flavour coefficient, observed at both P1 and P2. The pole orders and absent terms agree with infrared factorisation and coupling renormalisation; the finite coefficients shown here are nonzero at the two benchmarks. A dash means that the flavour coefficient is absent. All intermediate powers through $\epsilon^0$ are present in the corresponding bare and UV-renormalised coefficients.}
\label{tab:laurent-onsets}
\end{table}

For the tree-nonzero helicities, useful coefficients that are independent of kinematics are
\begin{align}
 \frac{b^{(1,0)}_{h,-2}}{\mathcal A_h^{(0)}}&=-6,&
 \frac{b^{(1,1)}_{h,-1}}{\mathcal A_h^{(0)}}&=\frac23,&
 \frac{b^{(2,1)}_{h,-3}}{\mathcal A_h^{(0)}}&=-3,\nonumber\\
 \frac{a^{(2,1)}_{h,-3}}{\mathcal A_h^{(0)}}&=-15,&
 \frac{a^{(2,2)}_{h,-2}}{\mathcal A_h^{(0)}}&=\frac83.
 \label{eq:flavour-leading-poles}
\end{align}
These relations, together with eq.~\eqref{eq:numerical-leading-poles}, are satisfied for all six MHV and NMHV configurations at both points.

A particularly simple feature of the flavour-resolved pole structure is
the absence of poles in the bare quadratic-flavour contribution.
Extracting $\rho^2$ from eq.~\eqref{eq:uv-renormalisation} gives
\begin{equation}
 \mathcal A_h^{(2,2)}
 =\mathcal B_h^{(2,2)}
  +\frac{2}{\epsilon}\mathcal B_h^{(1,1)}
  +\frac{4}{3\epsilon^2}\mathcal A_h^{(0)}.
 \label{eq:quadratic-flavour-uv}
\end{equation}
On the other hand, expanding eq.~\eqref{eq:catani-subtraction} at
quadratic order in $\rho$ yields
\begin{equation}
 \bigl[\mathcal A_h^{(2,2)}\bigr]_{\mathrm{poles}}
 =\frac{8}{3\epsilon^2}\mathcal A_h^{(0)}
  +\frac{2}{\epsilon}\,b^{(1,1)}_{h,0},
 \label{eq:quadratic-flavour-ir}
\end{equation}
where we used $a^{(1,1)}_{h,0}=b^{(1,1)}_{h,0}$. The logarithms in the
single poles of $I^{(1)}\mathcal A^{(1)}$ and $I^{(2)}\mathcal A^{(0)}$
cancel, as do the contributions from the linear-flavour part of $K$ and
the quadratic-flavour part of $H_g$ in eq.~\eqref{eq:catani-constants}. Together with
$b^{(1,1)}_{h,-1}=2\mathcal A_h^{(0)}/3$, eqs.~\eqref{eq:quadratic-flavour-uv}
and~\eqref{eq:quadratic-flavour-ir} imply
\begin{equation}
 \bigl[\mathcal B_h^{(2,2)}\bigr]_{\mathrm{poles}}=0 .
 \label{eq:quadratic-flavour-bare}
\end{equation}
The finiteness of the bare quadratic-flavour contribution thus follows
from coupling renormalisation and infrared factorisation. Our results
reproduce this prediction for all eight helicity configurations at both
phase-space points.

For all-plus and one-minus, the finite one-loop amplitude is rational and proportional to $1-\rho$~\cite{Bern:2005recurrence,Dunbar:2017analytic}. Evaluation of the analytic formulae at our exact momenta reproduces the numerical $\epsilon^0$ coefficients in both flavour sectors. At two loops the vanishing tree amplitude removes the $\mathbf I^{(2)}\mathcal A^{(0)}$ term, leaving
\begin{equation}
 \left.\mathcal A_h^{(2)}\right|_{\rm poles}
 =\left.\mathbf I^{(1)}\mathcal A_h^{(1)}\right|_{\rm poles},
 \qquad h=++++++, -+++++.
 \label{eq:tree-zero-pole-test}
\end{equation}
Consequently there are no cubic or quartic poles in these helicities, and $b^{(2,j)}_{h,-2}=-6b^{(1,j)}_{h,0}$ for $j=0,1$. The one-loop $\epsilon$ and $\epsilon^2$ terms are generally nonzero: finiteness and rationality of the leading term do not set them to zero. They contribute to the single pole and finite term when multiplied by $\mathbf I^{(1)}$.

\subsection{Comparison with the analytic all-plus amplitude}

In the pioneering work, Dunbar and Perkins~\cite{Dunbar:2016gjb} obtained a compact analytic expression for the leading-colour two-loop six-gluon all-plus amplitude in pure Yang--Mills theory.  Their construction extended the five-gluon analysis to six gluons. 
Their construction provides an important independent test of our calculation, sensitive to both the rational term and the physical sheet of the transcendental functions.

We briefly review the Dunbar--Perkins construction.  The all-plus tree amplitude vanishes, and the one-loop amplitude is finite and rational at order $\epsilon^0$.  In the conventions of ref.~\cite{Dunbar:2016gjb}, the bare partial amplitudes satisfy
\begin{align}
 A_{6,\mathrm{bare}}^{(2)} &= I_{6,\mathrm{lit}}^{(1)}(\epsilon)\,A_{6,\mathrm{bare}}^{(1)}(\epsilon)+F_6^{(2)}+\mathcal O(\epsilon),\nonumber\\
 I_{6,\mathrm{lit}}^{(1)}(\epsilon) &= -\frac{1}{\epsilon^2}\sum_{i=1}^{6}\left(\frac{\mu^2}{-s_{i,i+1}-i0}\right)^{\!\epsilon}+\frac{\pi^2}{2}.
\end{align}
The double pole $\epsilon^{-2}$ requires the one-loop amplitude through $\mathcal O(\epsilon^2)$.  The finite remainder $F_6^{(2)}=P_6^{(2)}+R_6^{(2)}$ separates naturally into a polylogarithmic part and a rational part.

Dunbar and Perkins wrote the polylogarithmic part as a cyclic sum of finite box functions~\cite{Dunbar:2016gjb},
\begin{equation}
 P_6^{(2)}=-\frac{i}{3\,\mathrm{PT}_6}\sum_{i=1}^{6}\sum_{r=1}^{2}c_{r,i}\,F^{2\mathrm{m}}_{6:r,i},
 \qquad \mathrm{PT}_6=\prod_{j=1}^{6}\langle j\,j{+}1\rangle.
\end{equation}
Each four-dimensional quadruple cut fixes a coefficient $c_{r,i}$ from three tree amplitudes and one all-plus one-loop amplitude.  The four arguments of each box function are the channel invariants $S=(K_1+K_2)^2$, $T=(K_2+K_3)^2$ and the squared masses $K_2^2$, $K_4^2$ of opposite corners.  The cases $r=1,2$ correspond to one-mass and two-mass-easy box integrals, respectively.

The four-dimensional cuts determine $P_6^{(2)}$, leaving the rational part $R_6^{(2)}$ to be computed separately.  Dunbar and Perkins reconstructed this part from its poles using augmented recursion~\cite{Dunbar:2016gjb,Dunbar:2017analytic}.  By varying three external momenta with a single complex parameter, each pole can be studied in turn.  Summing the pole contributions restores the cyclic symmetry among the six gluons and gives
\begin{equation}
 R_6^{(2)}=\frac{i}{36\,\mathrm{PT}_6}\sum_{i=1}^{6}G(i,i{+}1,i{+}2,i{+}3,i{+}4,i{+}5),
\end{equation}
where $G$ is defined in ref.~\cite{Dunbar:2016gjb}.  
An independent local-integrand calculation confirmed the rational term~\cite{Badger:2016ozp}, and the six-gluon result was subsequently extended to full colour~\cite{Dalgleish:2020mhd}.

We convert $F_6^{(2)}$ to our convention by matching loop normalisations and applying eqs.~\eqref{eq:uv-renormalisation}--\eqref{eq:catani-operators} at $\rho=0$,
\begin{equation}
  h^{(2,0)}_0 = F_6^{(2)} + \frac{\beta_0^{\mathrm{YM}}}{2}\,h^{(1,0)}_0\sum_{i=1}^{6} L_i,
  \qquad L_i=\log\frac{\mu^2}{-s_{i,i+1}-i0},
  \label{eq:dunbar-allplus-conversion}
\end{equation}
where $h^{(1,0)}_0$ is the finite one-loop coefficient.  For the planar coupling $a=N_c\alpha_s/(4\pi)$, the four-dimensional pure Yang--Mills beta function is $\mathrm{d}a/\mathrm{d}\ln\mu^2=-\beta_0^{\mathrm{YM}}a^2+\mathcal O(a^3)$ with $\beta_0^{\mathrm{YM}}=11/3$.  Dunbar and Perkins define $F_6^{(2)}$ by subtracting from the bare amplitude.  Our remainder uses Catani subtraction on the $\overline{\mathrm{MS}}$-renormalised amplitude.  In our Catani subtraction, each adjacent gluon pair contributes $+\beta_0^{\mathrm{YM}}/(2\epsilon)$ times the one-loop amplitude.  Summing over the six pairs gives $+3\beta_0^{\mathrm{YM}}/\epsilon$, which cancels the coefficient $-3\beta_0^{\mathrm{YM}}/\epsilon$ of the same amplitude in the $\overline{\mathrm{MS}}$ coupling counterterm of eq.~\eqref{eq:uv-renormalisation}.  The channel factors $e^{\epsilon L_i}$ then leave the finite logarithms in eq.~\eqref{eq:dunbar-allplus-conversion} with coefficient $\beta_0^{\mathrm{YM}}/2=11/6$.

We evaluate the analytic expression at the physical kinematic points P1 and P2 with $\mu^2=1$.  To continue the box functions to the physical $12\to3456$ region, we assign the Feynman $+i0$ prescription to each box invariant before forming ratios.  In particular, the dilogarithm with argument $1-K_2^2 K_4^2/(ST)$ requires tracking the phases of the individual factors, as in section~2.2 of ref.~\cite{Ellis:2007qk}.  Table~\ref{tab:dunbar-allplus} compares the converted result with our direct numerical evaluation.  The absolute difference between the complex remainders is below $10^{-30}$ at both points.

\begin{table}[htbp]
\centering
\begin{tabular}{lrr}
\toprule
Remainder & P1 & P2 \\
\midrule
$F_6^{(2)}$ & \makecell[r]{$-26.897523997455667972$\\$+0.626548790996025485\,i$} & \makecell[r]{$-95.512877335048209318$\\$+52.045315184579129572\,i$} \\
Dunbar--Perkins (converted) & \makecell[r]{$20.451671192136933995$\\$+64.245498390869838199\,i$} & \makecell[r]{$7.205322018377796545$\\$+144.332403338737017307\,i$} \\
This work & \makecell[r]{$20.451671192136933995$\\$+64.245498390869838199\,i$} & \makecell[r]{$7.205322018377796545$\\$+144.332403338737017307\,i$} \\
Difference & $<10^{-30}$ & $<10^{-30}$ \\
\bottomrule
\end{tabular}
\caption{Leading-colour two-loop all-plus remainders in pure Yang--Mills theory at P1 and P2.  $F_6^{(2)}$ is in the original Dunbar--Perkins convention.  $\Delta$ is the absolute difference between the converted and direct results before rounding.}
\label{tab:dunbar-allplus}
\end{table}

We conclude that, after matching subtraction conventions, our numerical two-loop all-plus remainder agrees with the analytic result of Dunbar and Perkins~\cite{Dunbar:2016gjb}.


\subsection{Comparison with known bootstrap results}\label{sec:bootstrap_comparison}


Reference~\cite{Carrolo:2025bootstrap} achieved the first, beyond one loop, QCD bootstrap of the maximal-weight symbol of a gluon scattering amplitude in massless QCD.  The central insight was to use four-dimensional leading singularities as a basis for the rational prefactors.  For the planar two-loop six-gluon finite remainder with $--++++$ helicity, physical constraints, including soft and collinear limits,  fixed the unique weight-four symbol, within the known six-point function space~\cite{Abreu:2024sixpoint,Henn:2025space}.  The subsequent analysis~\cite{Carrolo:2026qcd} extends the calculation to all three inequivalent MHV helicity configurations and includes contributions from closed loops of fundamental quarks.  An important ingredient in this extension is the prescriptive unitarity construction ~\cite{Bourjaily:2017prescriptive}.  It fixes the coefficients of infrared-finite basis integrands on their defining cuts, reducing the number of functions to be determined by the bootstrap.



We compare the two-loop weight-four symbols of our MHV finite remainders with the bootstrap results of refs.~\cite{Carrolo:2025bootstrap,Carrolo:2026qcd}.  We match the tree-level normalisation and infrared subtraction convention and evaluate the rational prefactors at the kinematic point P1 and P2.  For the $--++++$, $-+-+++$ and $-++-++$ helicities, the $\rho^0$ and $\rho^1$ symbols agree exactly, word by word, at both points.

At order $\rho^2$, the weight-four symbol vanishes for the $--++++$ and $-+-+++$ helicities in both calculations.  For the $-++-++$ helicity, the kissing-box integral contributes to the terms proportional to $\rho^2$ in the bootstrap result~\cite{Carrolo:2026qcd} with tree-normalised prefactor $T_{14,2356}^{(2),\mathrm{kb}}=T_1+T_2+T_3+T_4$.  With the common denominator $\mathcal D=\langle14\rangle^4\langle26\rangle^4\langle35\rangle^4$,
\begin{equation}
\begin{alignedat}{2}
  T_1 &= \frac{\langle12\rangle\langle16\rangle^3\langle25\rangle^3\langle34\rangle^3\langle36\rangle\langle45\rangle}{\mathcal D}, &\quad T_2 &= \frac{\langle12\rangle^3\langle16\rangle\langle25\rangle\langle34\rangle\langle36\rangle^3\langle45\rangle^3}{\mathcal D}, \\[3pt]
  T_3 &= \frac{\langle12\rangle\langle16\rangle^3\langle23\rangle^3\langle34\rangle\langle45\rangle^3\langle56\rangle}{\mathcal D}, &\quad T_4 &= \frac{\langle12\rangle^3\langle16\rangle\langle23\rangle\langle34\rangle^3\langle45\rangle\langle56\rangle^3}{\mathcal D}.
\end{alignedat}
\end{equation}
Our direct calculation and a double check of the four-quark tree amplitudes on the kissing-box cut~\cite{Carrolo:privatePrefactor} support the replacement
\begin{equation}
T_{14,2356}^{(2),\mathrm{kb}}\;\longrightarrow\;
  \frac{\langle23\rangle\langle56\rangle}{\langle25\rangle\langle36\rangle}\,(T_1+T_2)+T_3+T_4 .
\end{equation}
After this replacement, the two calculations agree exactly on the weight-four $\rho^2$ symbol at both P1 and P2.

Completing our weight-four MHV letter sets under cyclic permutations and reflections reproduces the 137-letter alphabet of ref.~\cite{Carrolo:2026qcd}.  The lower-weight MHV symbols also use only letters from this alphabet.

\section{Conclusion and Outlook}
We have computed the planar leading-colour two-loop six-gluon amplitudes in massless QCD at phase-space points in the physical $2\to4$ region.  For each of the eight independent helicity configurations, we obtained the pure-gluon contribution and both the linear and quadratic terms in $N_f/N_c$ from massless quark loops.  We generated the Feynman diagrams with QGRAF and used IBP identities to express the one- and two-loop amplitudes in terms of pure integrals.  At each point, we fixed the Mandelstam invariants to exact rational values while retaining the full dependence on the space-time dimension $D$ throughout the reduction.  We evaluated the pure integrals with AMFlow and used \textsc{CHESS} to cross-check the DP and HB integrals by transporting their boundary values within the physical region.  We provide high-precision numerical results for the bare and $\overline{\mathrm{MS}}$-renormalised amplitudes and for the finite remainders obtained by Catani subtraction.  Combining the exact reduction coefficients with the known symbols of the pure integrals~\cite{Abreu:2024sixpoint,Henn:2025space}, we also determined the symbols of the finite remainders through weight four.

We verified our results through several independent checks.  At physical scattering kinematic points, the Ward identities hold for all six external gluons, separately for each helicity configuration and each power of $N_f/N_c$.  
The UV-renormalised amplitudes reproduce the complete pole structure predicted by infrared factorisation~\cite{Catani:1998nv,Becher:2009cu,Gardi:2009qi} to high numerical precision.  After matching subtraction conventions, we find that our two-loop all-plus finite remainder in pure Yang--Mills theory agrees with the analytic result~\cite{Dunbar:2016gjb} to high precision.  For the $--++++$, $-+-+++$ and $-++-++$ helicities, the weight-four symbols of our MHV finite remainders agree exactly with the bootstrap results~\cite{Carrolo:2025bootstrap,Carrolo:2026qcd} at each order in $N_f/N_c$.  This comparison uses the corrected kissing-box prefactor for $(N_f/N_c)^2$ term of the $-++-++$ helicity amplitude.

Our calculation provides a key ingredient for NNLO predictions of four-jet production at hadron colliders.  In the $gg\to gggg$ channel, the interference of the two-loop amplitude with the tree amplitude combines with the squared one-loop amplitude to give the double-virtual contribution at leading colour.  A fully differential NNLO calculation also requires the remaining partonic channels, real--virtual and double-real contributions, infrared subtraction.  A particularly promising observable for determining $\alpha_s$ is the ratio of inclusive four-jet to three-jet cross sections~\cite{Badger:2013JetRatios}, which is proportional to $\alpha_s$ at leading order.  Differential predictions would also allow precision tests of QCD through the four-jet invariant mass spectrum and angular correlations measured at the LHC~\cite{ATLAS:2015xtc}.  In particular, a more precise prediction for angular correlations in single-parton scattering would help disentangle the double-parton scattering contribution to four-jet events~\cite{CMS:2021FourJetDPS}.

We determine the complete $148$-letter symbol alphabet of the planar two-loop six-gluon finite remainders in massless QCD.  The $137$-letter alphabet of the MHV bootstrap~\cite{Carrolo:2025bootstrap,Carrolo:2026qcd} suffices for the MHV sector at all weights through four.  Reference~\cite{Carrolo:2026qcd} identified a double-triangle cut with NMHV helicity counting.  
As shown in figure~\ref{fig:new-letter-sectors}, we trace $9$ of the $11$ additional NMHV letters to double-triangle diagrams and the remaining two to four-propagator diagrams with three massive external legs.  The alphabet and the symbol words found here provide valuable constraints on future bootstrap calculations of the NMHV amplitudes and the lower-weight terms for all helicities.


Our work also advances the methodology of multiloop amplitude calculations by demonstrating the efficiency of the Chebyshev pseudospectral method for evaluating Feynman integrals.  With \textsc{CHESS}~\cite{LiuZhang:CHESS}, we treat the DP and HB families together for all twelve permutations in $D_6$, transporting $3523$ pure integrals from the base point to another point through weight four.  The transported values agree with independent AMFlow evaluations to high precision.


Several future directions follow from this work:
 The planar integral families used here also enter six-parton amplitudes with one, two or three external quark--antiquark pairs.  Extending our calculation to these channels would complete the set of leading-colour two-loop amplitudes needed for NNLO four-jet production in massless QCD.  It would also test whether the $148$-letter alphabet of the six-gluon finite remainders suffices for amplitudes with external quarks.  Another goal is an analytic determination of the planar two-loop finite remainders for all helicities.  The symbol words identified here constrain the bootstrap ansatz at each weight, while our high-precision numerical results can help fix contributions beyond the symbol, such as products of zeta values with lower-weight functions.  Beyond the planar limit, the key challenge is to compute the non-planar Feynman diagrams.  Combining the planar and non-planar contributions in the single-, double- and triple-trace sectors would then yield the full colour dependence of the two-loop six-gluon amplitudes.

\section*{Acknowledgement}
We thank Lorenzo Tancredi for his contributions to the early stages of this project and reading our manuscript.  We also thank Simon Badger, S{\'e}rgio Carr{\^o}lo, Johannes Henn, Antonela Matija\v{s}i\'{c}, Yingxuan Xu and Qinglin Yang for enlightening discussions.  We are particularly grateful to Dmitry Chicherin for providing the momentum twistor parametrisation of the physical scattering region.  YW is supported by ANR grant ANR-24-CE31-7996.  YZ is supported by the National Natural Science Foundation of China under grants 12575078 and 12247103.  Large language models (primarily GPT-6 Astra) were used under the authors' supervision to assist with diagram analysis and language editing.  The authors take full responsibility for the results and the final manuscript.

\clearpage
\appendix
\section{Two-loop Laurent coefficients}
\label{app:numerical-laurent}
The following tables give all five Laurent coefficients of each bare two-loop amplitude at P1 and P2, separated into the three powers of $\rho$. We use the reference amplitudes in eq.~\eqref{eq:numerical-normalization} and table~\ref{tab:numeric-normalizations},
\begin{equation}
 \widehat{\mathcal B}^{(2)}_h
 =\frac{\mathcal B^{(2)}_h}{\mathcal N_h}
 =\sum_{j=0}^2\rho^j\sum_{k=-4}^0
       \widehat b^{(2,j)}_{h,k}\epsilon^k+\mathcal O(\epsilon).
\end{equation}
Thus the original amplitude follows by multiplying every entry by the same complex number $\mathcal N_h$, independently of flavour and Laurent order. Zeros denote terms absent at the displayed precision. The separate numerical supplement also lists the amplitude-level bare, UV-renormalised and finite-remainder coefficients at both loop orders, including the one-loop $\epsilon$ and $\epsilon^2$ terms.
\begin{table}[!ht]
\centering
\scriptsize
\setlength{\tabcolsep}{3pt}
\begin{tabular}{clrrrrr}
\toprule
Helicity & & $\epsilon^{-4}$ & $\epsilon^{-3}$ & $\epsilon^{-2}$ & $\epsilon^{-1}$ & $\epsilon^{0}$\\
\midrule
$++++++$ & $\mathrm{Re}$ & $0$ & $0$ & $-6.00000000$ & $17.9820446$ & $25.6067675$\\
 & $\mathrm{Im}$ & $0$ & $0$ & $0$ & $-22.6884362$ & $61.5292850$\\
\addlinespace[2pt]
$-+++++$ & $\mathrm{Re}$ & $0$ & $0$ & $-6.00000000$ & $6.10683954$ & $90.5810884$\\
 & $\mathrm{Im}$ & $0$ & $0$ & $0$ & $-36.8495140$ & $16.1157245$\\
\addlinespace[2pt]
$--++++$ & $\mathrm{Re}$ & $18.0000000$ & $-39.7792104$ & $-125.470893$ & $243.399363$ & $290.235188$\\
 & $\mathrm{Im}$ & $0$ & $75.3982237$ & $-157.627068$ & $-165.345699$ & $126.785281$\\
\addlinespace[2pt]
$-+-+++$ & $\mathrm{Re}$ & $18.0000000$ & $-39.7792104$ & $-119.500689$ & $224.573791$ & $345.958876$\\
 & $\mathrm{Im}$ & $0$ & $75.3982237$ & $-149.635013$ & $-159.603991$ & $112.992319$\\
\addlinespace[2pt]
$-++-++$ & $\mathrm{Re}$ & $18.0000000$ & $-39.7792104$ & $-120.636774$ & $-5.73496599$ & $138.823724$\\
 & $\mathrm{Im}$ & $0$ & $75.3982237$ & $-86.6389444$ & $-147.393471$ & $-362.658232$\\
\addlinespace[2pt]
$---+++$ & $\mathrm{Re}$ & $18.0000000$ & $-39.7792104$ & $-153.455079$ & $117.707459$ & $496.542930$\\
 & $\mathrm{Im}$ & $0$ & $75.3982237$ & $-121.542950$ & $-277.523711$ & $-163.581049$\\
\addlinespace[2pt]
$--+-++$ & $\mathrm{Re}$ & $18.0000000$ & $-39.7792104$ & $-122.834180$ & $241.744819$ & $227.111021$\\
 & $\mathrm{Im}$ & $0$ & $75.3982237$ & $-155.857842$ & $-145.046643$ & $122.162282$\\
\addlinespace[2pt]
$-+-+-+$ & $\mathrm{Re}$ & $18.0000000$ & $-39.7792104$ & $-105.662545$ & $48.3837184$ & $2.56711311$\\
 & $\mathrm{Im}$ & $0$ & $75.3982237$ & $-99.0072351$ & $-73.6422303$ & $-200.741022$\\
\bottomrule
\end{tabular}
\caption{Bare two-loop coefficients $\widehat b^{(2,0)}_{h,k}$ at P1, multiplying $\rho^{0}$. Real and imaginary parts are shown on consecutive rows.}
\label{tab:bare-P1-0}
\end{table}
\begin{table}[!ht]
\centering
\scriptsize
\setlength{\tabcolsep}{3pt}
\begin{tabular}{clrrrrr}
\toprule
Helicity & & $\epsilon^{-4}$ & $\epsilon^{-3}$ & $\epsilon^{-2}$ & $\epsilon^{-1}$ & $\epsilon^{0}$\\
\midrule
$++++++$ & $\mathrm{Re}$ & $0$ & $0$ & $-6.00000000$ & $16.6947628$ & $10.6671427$\\
 & $\mathrm{Im}$ & $0$ & $0$ & $0$ & $-22.3794780$ & $51.6833666$\\
\addlinespace[2pt]
$-+++++$ & $\mathrm{Re}$ & $0$ & $0$ & $-6.00000000$ & $1.94354580$ & $72.4319574$\\
 & $\mathrm{Im}$ & $0$ & $0$ & $0$ & $-32.3338096$ & $-12.6443538$\\
\addlinespace[2pt]
$--++++$ & $\mathrm{Re}$ & $18.0000000$ & $-22.3486389$ & $-65.4145133$ & $28.7533588$ & $-546.146400$\\
 & $\mathrm{Im}$ & $0$ & $75.3982237$ & $-65.6678965$ & $142.443027$ & $-133.003814$\\
\addlinespace[2pt]
$-+-+++$ & $\mathrm{Re}$ & $18.0000000$ & $-22.3486389$ & $-57.8556182$ & $-110.116682$ & $-571.323878$\\
 & $\mathrm{Im}$ & $0$ & $75.3982237$ & $-33.8556291$ & $156.965121$ & $-405.235372$\\
\addlinespace[2pt]
$-++-++$ & $\mathrm{Re}$ & $18.0000000$ & $-22.3486389$ & $-63.3943012$ & $-210.788276$ & $-764.476015$\\
 & $\mathrm{Im}$ & $0$ & $75.3982237$ & $1.85319493$ & $169.098316$ & $-404.852676$\\
\addlinespace[2pt]
$---+++$ & $\mathrm{Re}$ & $18.0000000$ & $-22.3486389$ & $-33.6216183$ & $-15.2555024$ & $-802.035342$\\
 & $\mathrm{Im}$ & $0$ & $75.3982237$ & $-50.2480513$ & $263.244267$ & $-65.7761729$\\
\addlinespace[2pt]
$--+-++$ & $\mathrm{Re}$ & $18.0000000$ & $-22.3486389$ & $-62.9839861$ & $31.7769849$ & $-575.587567$\\
 & $\mathrm{Im}$ & $0$ & $75.3982237$ & $-64.0424241$ & $156.323851$ & $-110.795466$\\
\addlinespace[2pt]
$-+-+-+$ & $\mathrm{Re}$ & $18.0000000$ & $-22.3486389$ & $-43.5449569$ & $-180.133492$ & $-866.989963$\\
 & $\mathrm{Im}$ & $0$ & $75.3982237$ & $-3.50060000$ & $256.399956$ & $-286.829121$\\
\bottomrule
\end{tabular}
\caption{Bare two-loop coefficients $\widehat b^{(2,0)}_{h,k}$ at P2, multiplying $\rho^{0}$. Real and imaginary parts are shown on consecutive rows.}
\label{tab:bare-P2-0}
\end{table}
\clearpage
\begin{table}[!ht]
\centering
\scriptsize
\setlength{\tabcolsep}{3pt}
\begin{tabular}{clrrrrr}
\toprule
Helicity & & $\epsilon^{-4}$ & $\epsilon^{-3}$ & $\epsilon^{-2}$ & $\epsilon^{-1}$ & $\epsilon^{0}$\\
\midrule
$++++++$ & $\mathrm{Re}$ & $0$ & $0$ & $6.00000000$ & $-11.9820446$ & $-40.1935814$\\
 & $\mathrm{Im}$ & $0$ & $0$ & $0$ & $22.6884362$ & $-38.8574839$\\
\addlinespace[2pt]
$-+++++$ & $\mathrm{Re}$ & $0$ & $0$ & $6.00000000$ & $-0.106839537$ & $-94.9324553$\\
 & $\mathrm{Im}$ & $0$ & $0$ & $0$ & $36.8495140$ & $19.9817827$\\
\addlinespace[2pt]
$--++++$ & $\mathrm{Re}$ & $0$ & $-3.00000000$ & $9.71425833$ & $-10.6545836$ & $-75.2855117$\\
 & $\mathrm{Im}$ & $0$ & $0$ & $-4.22893972$ & $34.8101082$ & $-48.9819220$\\
\addlinespace[2pt]
$-+-+++$ & $\mathrm{Re}$ & $0$ & $-3.00000000$ & $5.65729662$ & $-19.1396442$ & $-47.4727413$\\
 & $\mathrm{Im}$ & $0$ & $0$ & $-4.17544122$ & $19.4359771$ & $-86.0492593$\\
\addlinespace[2pt]
$-++-++$ & $\mathrm{Re}$ & $0$ & $-3.00000000$ & $7.98714631$ & $32.6848975$ & $-33.5414888$\\
 & $\mathrm{Im}$ & $0$ & $0$ & $-16.9232811$ & $27.1236674$ & $65.0229847$\\
\addlinespace[2pt]
$---+++$ & $\mathrm{Re}$ & $0$ & $-3.00000000$ & $12.9170965$ & $11.5181889$ & $-100.304473$\\
 & $\mathrm{Im}$ & $0$ & $0$ & $-8.33326622$ & $42.5709940$ & $32.9682241$\\
\addlinespace[2pt]
$--+-++$ & $\mathrm{Re}$ & $0$ & $-3.00000000$ & $9.40988886$ & $-0.901396573$ & $-78.3604348$\\
 & $\mathrm{Im}$ & $0$ & $0$ & $-6.45742810$ & $36.5035559$ & $-28.7989591$\\
\addlinespace[2pt]
$-+-+-+$ & $\mathrm{Re}$ & $0$ & $-3.00000000$ & $5.78223340$ & $32.9776294$ & $-5.06037172$\\
 & $\mathrm{Im}$ & $0$ & $0$ & $-16.1235835$ & $16.3485970$ & $60.6160936$\\
\bottomrule
\end{tabular}
\caption{Bare two-loop coefficients $\widehat b^{(2,1)}_{h,k}$ at P1, multiplying $\rho^{1}$. Real and imaginary parts are shown on consecutive rows.}
\label{tab:bare-P1-1}
\end{table}
\begin{table}[!ht]
\centering
\scriptsize
\setlength{\tabcolsep}{3pt}
\begin{tabular}{clrrrrr}
\toprule
Helicity & & $\epsilon^{-4}$ & $\epsilon^{-3}$ & $\epsilon^{-2}$ & $\epsilon^{-1}$ & $\epsilon^{0}$\\
\midrule
$++++++$ & $\mathrm{Re}$ & $0$ & $0$ & $6.00000000$ & $-10.6947628$ & $-24.0912339$\\
 & $\mathrm{Im}$ & $0$ & $0$ & $0$ & $22.3794780$ & $-29.2799529$\\
\addlinespace[2pt]
$-+++++$ & $\mathrm{Re}$ & $0$ & $0$ & $6.00000000$ & $4.05645420$ & $-71.4084149$\\
 & $\mathrm{Im}$ & $0$ & $0$ & $0$ & $32.3338096$ & $44.3638452$\\
\addlinespace[2pt]
$--++++$ & $\mathrm{Re}$ & $0$ & $-3.00000000$ & $9.39022272$ & $-8.45289525$ & $-41.8683282$\\
 & $\mathrm{Im}$ & $0$ & $0$ & $-4.35295641$ & $35.6957710$ & $-3.47765142$\\
\addlinespace[2pt]
$-+-+++$ & $\mathrm{Re}$ & $0$ & $-3.00000000$ & $7.33623533$ & $13.1643270$ & $-40.7614194$\\
 & $\mathrm{Im}$ & $0$ & $0$ & $-9.50162097$ & $31.6139471$ & $51.0077620$\\
\addlinespace[2pt]
$-++-++$ & $\mathrm{Re}$ & $0$ & $-3.00000000$ & $8.45586611$ & $34.4422510$ & $6.33327305$\\
 & $\mathrm{Im}$ & $0$ & $0$ & $-16.6558963$ & $27.5192335$ & $72.0305413$\\
\addlinespace[2pt]
$---+++$ & $\mathrm{Re}$ & $0$ & $-3.00000000$ & $3.34987070$ & $1.58748248$ & $22.8432229$\\
 & $\mathrm{Im}$ & $0$ & $0$ & $-11.1158857$ & $15.6062006$ & $-38.0890920$\\
\addlinespace[2pt]
$--+-++$ & $\mathrm{Re}$ & $0$ & $-3.00000000$ & $8.36431231$ & $-5.45525129$ & $-35.9490558$\\
 & $\mathrm{Im}$ & $0$ & $0$ & $-5.29427164$ & $32.5265457$ & $-2.28561711$\\
\addlinespace[2pt]
$-+-+-+$ & $\mathrm{Re}$ & $0$ & $-3.00000000$ & $5.18982919$ & $30.3733721$ & $24.6642283$\\
 & $\mathrm{Im}$ & $0$ & $0$ & $-15.7907314$ & $15.7395649$ & $53.6514693$\\
\bottomrule
\end{tabular}
\caption{Bare two-loop coefficients $\widehat b^{(2,1)}_{h,k}$ at P2, multiplying $\rho^{1}$. Real and imaginary parts are shown on consecutive rows.}
\label{tab:bare-P2-1}
\end{table}
\clearpage
\begin{table}[!ht]
\centering
\scriptsize
\setlength{\tabcolsep}{3pt}
\begin{tabular}{clrrrrr}
\toprule
Helicity & & $\epsilon^{-4}$ & $\epsilon^{-3}$ & $\epsilon^{-2}$ & $\epsilon^{-1}$ & $\epsilon^{0}$\\
\midrule
$++++++$ & $\mathrm{Re}$ & $0$ & $0$ & $0$ & $0$ & $-0.393957831$\\
 & $\mathrm{Im}$ & $0$ & $0$ & $0$ & $0$ & $0.0784173430$\\
\addlinespace[2pt]
$-+++++$ & $\mathrm{Re}$ & $0$ & $0$ & $0$ & $0$ & $1.44703939$\\
 & $\mathrm{Im}$ & $0$ & $0$ & $0$ & $0$ & $-0.845439214$\\
\addlinespace[2pt]
$--++++$ & $\mathrm{Re}$ & $0$ & $0$ & $0$ & $0$ & $0.141868669$\\
 & $\mathrm{Im}$ & $0$ & $0$ & $0$ & $0$ & $0.131611272$\\
\addlinespace[2pt]
$-+-+++$ & $\mathrm{Re}$ & $0$ & $0$ & $0$ & $0$ & $-1.00620791$\\
 & $\mathrm{Im}$ & $0$ & $0$ & $0$ & $0$ & $-0.862702850$\\
\addlinespace[2pt]
$-++-++$ & $\mathrm{Re}$ & $0$ & $0$ & $0$ & $0$ & $-0.396684038$\\
 & $\mathrm{Im}$ & $0$ & $0$ & $0$ & $0$ & $0.0561851996$\\
\addlinespace[2pt]
$---+++$ & $\mathrm{Re}$ & $0$ & $0$ & $0$ & $0$ & $-0.451933299$\\
 & $\mathrm{Im}$ & $0$ & $0$ & $0$ & $0$ & $2.29596308$\\
\addlinespace[2pt]
$--+-++$ & $\mathrm{Re}$ & $0$ & $0$ & $0$ & $0$ & $0.0804818078$\\
 & $\mathrm{Im}$ & $0$ & $0$ & $0$ & $0$ & $0.00294672082$\\
\addlinespace[2pt]
$-+-+-+$ & $\mathrm{Re}$ & $0$ & $0$ & $0$ & $0$ & $0.0293538523$\\
 & $\mathrm{Im}$ & $0$ & $0$ & $0$ & $0$ & $0.0441335834$\\
\bottomrule
\end{tabular}
\caption{Bare two-loop coefficients $\widehat b^{(2,2)}_{h,k}$ at P1, multiplying $\rho^{2}$. Real and imaginary parts are shown on consecutive rows.}
\label{tab:bare-P1-2}
\end{table}
\begin{table}[!ht]
\centering
\scriptsize
\setlength{\tabcolsep}{3pt}
\begin{tabular}{clrrrrr}
\toprule
Helicity & & $\epsilon^{-4}$ & $\epsilon^{-3}$ & $\epsilon^{-2}$ & $\epsilon^{-1}$ & $\epsilon^{0}$\\
\midrule
$++++++$ & $\mathrm{Re}$ & $0$ & $0$ & $0$ & $0$ & $-0.265798701$\\
 & $\mathrm{Im}$ & $0$ & $0$ & $0$ & $0$ & $0.0968746200$\\
\addlinespace[2pt]
$-+++++$ & $\mathrm{Re}$ & $0$ & $0$ & $0$ & $0$ & $1.50481801$\\
 & $\mathrm{Im}$ & $0$ & $0$ & $0$ & $0$ & $0.127941864$\\
\addlinespace[2pt]
$--++++$ & $\mathrm{Re}$ & $0$ & $0$ & $0$ & $0$ & $0.105906355$\\
 & $\mathrm{Im}$ & $0$ & $0$ & $0$ & $0$ & $0.161309645$\\
\addlinespace[2pt]
$-+-+++$ & $\mathrm{Re}$ & $0$ & $0$ & $0$ & $0$ & $-0.283196818$\\
 & $\mathrm{Im}$ & $0$ & $0$ & $0$ & $0$ & $0.313525099$\\
\addlinespace[2pt]
$-++-++$ & $\mathrm{Re}$ & $0$ & $0$ & $0$ & $0$ & $-0.108292210$\\
 & $\mathrm{Im}$ & $0$ & $0$ & $0$ & $0$ & $0.0634534163$\\
\addlinespace[2pt]
$---+++$ & $\mathrm{Re}$ & $0$ & $0$ & $0$ & $0$ & $-2.98730891$\\
 & $\mathrm{Im}$ & $0$ & $0$ & $0$ & $0$ & $-1.22225502$\\
\addlinespace[2pt]
$--+-++$ & $\mathrm{Re}$ & $0$ & $0$ & $0$ & $0$ & $0.136486524$\\
 & $\mathrm{Im}$ & $0$ & $0$ & $0$ & $0$ & $-0.0432201486$\\
\addlinespace[2pt]
$-+-+-+$ & $\mathrm{Re}$ & $0$ & $0$ & $0$ & $0$ & $0.0919134757$\\
 & $\mathrm{Im}$ & $0$ & $0$ & $0$ & $0$ & $-0.0326445653$\\
\bottomrule
\end{tabular}
\caption{Bare two-loop coefficients $\widehat b^{(2,2)}_{h,k}$ at P2, multiplying $\rho^{2}$. Real and imaginary parts are shown on consecutive rows.}
\label{tab:bare-P2-2}
\end{table}
\clearpage

\providecommand{\href}[2]{#2}\begingroup\raggedright\endgroup

\end{document}